\documentclass[preprint,onecolumn,nofootinbib]{revtex4-1}
\pdfoutput=1

\usepackage[colorlinks=true,linkcolor=blue,urlcolor=blue,filecolor=black,citecolor=blue,pdfstartview=FitV,pdftitle={},pdfsubject={},pdfkeywords={},pdfpagemode=None,bookmarksopen=true]{hyperref}
\usepackage{graphicx}
\usepackage{amsmath}
\usepackage{amsfonts}
\usepackage{amssymb,ulem}
\usepackage[font=footnotesize,labelfont=bf,justification=justified,singlelinecheck=false]{caption}
\usepackage{subcaption}
\usepackage{color}%
\usepackage{dcolumn}
\usepackage[utf8]{inputenc}
\newcommand{\f}{\begin{equation}}
	\newcommand{\ff}{\end{equation}}
\newcommand{\fa}{\begin{eqnarray}}
	\newcommand{\ffa}{\end{eqnarray}}

\makeatletter
\long\def\@makecaption#1#2{%
	\par\vskip\abovecaptionskip
	\begingroup\footnotesize\rmfamily
	\sbox\@tempboxa{\textbf{#1:}\ #2}%
	\ifdim\wd\@tempboxa>\hsize
	\leftskip\z@skip\rightskip\z@skip\parfillskip=0pt plus 1fil\relax
	\parindent\z@\noindent
	\textbf{#1:}\ #2\par
	\else
	\hb@xt@\hsize{\hfil\unhbox\@tempboxa\hfil}%
	\fi
	\endgroup\vskip\belowcaptionskip}
\makeatother
\begin{document}
\raggedbottom
\allowdisplaybreaks[4]
\interdisplaylinepenalty=0
\title{Charged-Particle Dynamics in an $\alpha'$-corrected Reissner--Nordstr\"om--AdS Black Hole and Its Relation to the First-Order Phase Transition}
	\author{Zheng Li$^{1}$}
	\author{Da-Zhu Ma$^{2}$}
	\thanks{mdzhbmy@126.com, Corresponding author}
	\author{Xiao-Xiao Xu$^{1}$}
	\affiliation{\small{$^1$~School of Mathematics and Statistics, Hubei Minzu University, Enshi 445000, China}}
	\affiliation{\small{$^2$~College of Intelligent Systems Science and Engineering, Hubei Minzu University, Enshi 445000, China}}
	
	\begin{abstract}
We study the motion of a charged test particle around an $\alpha'$-corrected Reissner--Nordstr\"om--anti-de Sitter black hole immersed in a weak external magnetic field, and numerically examine whether the order--chaos transition of the orbits is related to the first-order phase transition of the black hole. We decompose the Hamiltonian into nine parts and construct second- and fourth-order explicit symplectic integrators. Using Poincar\'e sections and the fast Lyapunov indicator (FLI), we find that the magnetic field is the primary origin of chaos; increasing the energy $E$, the magnetic parameter $\beta$ or the AdS radius $l$ drives the motion from order to chaos, whereas increasing the angular momentum $L$ or the charge parameter $p$ makes it more regular.  We then compare the transition points $(l_t,p_t)$ of the orbital dynamics with the critical points $(l_c,p_c)$ of the first-order phase transition. The trends of the two variations are consistent, indicating that near the first-order phase transition point of a black hole, the particle dynamics likewise exhibits a transition between order and chaos.
	\end{abstract}

	\maketitle

\section{Introduction}

The detection of gravitational waves from binary black hole mergers \cite{Abbott2016} and the imaging of the supermassive black holes in M87 and at the center of the Milky Way \cite{EHT2019a,EHT2022a} have provided direct observational evidence for black holes and have turned the strong-field regime of gravity into a testing ground for theories beyond general relativity. In particular, the black hole shadow is determined by the spacetime geometry near the horizon, so its size and shape directly reflect the underlying theory of gravity. The observed shadows agree well with the predictions of general relativity, yet they still leave room for small deviations, which motivates the study of black holes in corrected and modified gravity.

The Reissner--Nordstr\"om (RN) black hole is the static, spherically symmetric charged solution of the Einstein--Maxwell equations, and adding a negative cosmological constant gives the RN-AdS black hole. As the simplest charged generalization of the Schwarzschild solution, the RN black hole is the basic model for studying how a gauge charge changes the horizon structure and thermodynamics of a black hole: the charge introduces an inner and an outer horizon and an extremal limit, and it also affects the motion of test particles around the black hole. In the AdS case, the charge is essential for the thermodynamics. Neutral Schwarzschild-AdS black holes only show the Hawking--Page transition, whereas the RN-AdS black hole has a richer phase structure including a first-order transition, which makes it a standard model for black hole thermodynamics. Hawking and Page found a thermal phase transition of Schwarzschild-AdS black holes \cite{Hawking1983}, and Chamblin \textit{et al.} later showed that charged AdS black holes undergo a first-order phase transition similar to the liquid--gas transition \cite{Chamblin1999a}. After the cosmological constant was treated as a thermodynamic pressure, Kubiz\v{n}\'ak and Mann established the $P$--$V$ criticality of the RN-AdS black hole in the extended phase space \cite{Kubiznak2012}, and similar behavior was found for many other AdS black holes \cite{Kubiznak2017}. In string theory, higher-order corrections to the Einstein action modify black hole solutions \cite{Cano2019}, and the corrections to the RN black hole were obtained in \cite{Cano2020}. Since the RN solution has a simple, analytic metric function, it provides a convenient reference background for such corrections, and the properties of the corrected black hole can be compared directly with those of the uncorrected one. The corresponding $\alpha'$-corrected RN-AdS black hole was then studied in the extended phase space, where a first-order phase transition between small and large black holes was found \cite{Pourhassan2024}.

The chaotic dynamics of particles around black holes has also been widely studied. An external magnetic field, which breaks integrability, can make the motion of charged particles chaotic \cite{Frolov2010,Li2019,Yi2020}. Poincar\'e sections, Lyapunov exponents and the fast Lyapunov indicator (FLI) \cite{Froeschle1997} are commonly used to detect chaos. Since the long-time integration of non-integrable systems requires reliable algorithms, symplectic integrators, whose energy error stays bounded, have become an important tool \cite{SanzSerna1992}. More recently, explicit symplectic integrators have been constructed for several black hole spacetimes by splitting the Hamiltonian \cite{Wang2021a,Wang2021c}, and they have been applied to hairy, quantum-corrected and Kerr--MOG black holes \cite{Cao2024,Lu2024,Xu2025}. Chaos has also been connected with black hole thermodynamics, for example through the Lyapunov exponents of unstable circular orbits, which can probe black hole phase transitions \cite{Guo2022,Yang2023,Gogoi2024}. Shukla \textit{et al.} further computed the Lyapunov exponents of null and timelike geodesics in dyonic, Bardeen, Gauss--Bonnet and massive gravity AdS black holes, and showed that their structure can probe black hole phase transitions \cite{Shukla2024}.

Previous studies of the relation between chaos and black hole phase transitions have focused on the Lyapunov exponents of unstable circular orbits, while whether the transition between regular and chaotic motion itself is related to the first-order phase transition remains unclear. For the $\alpha'$-corrected RN-AdS black hole, the phase structure and the motion of test particles are both determined by the same metric function, so it is natural to ask whether the first-order phase transition leaves a trace in the particle dynamics. In this paper, we study the chaotic dynamics of a charged test particle around the $\alpha'$-corrected RN-AdS black hole immersed in a weak external magnetic field, which breaks the integrability of the system. We construct explicit symplectic integrators for this system, and use Poincar\'e sections and the FLI to identify regular and chaotic orbits. We first analyze how the particle energy, the angular momentum, the magnetic parameter, the AdS radius and the charge parameter affect the chaos, and then compare the transition points between order and chaos with the critical points of the first-order phase transition of the black hole. This comparison allows us to examine whether the order--chaos transition of the orbits is related to the first-order phase transition.

The paper is organized as follows. Section~\ref{LyCKBH} introduces the black hole model and the Hamiltonian of the charged particle. Section~\ref{LyCKBH1} constructs the explicit symplectic integrators. Section~\ref{LyCKBH2} uses the FLI to analyze the effect of the parameters on the chaos and compares the results with the first-order phase transition. Section~\ref{LyCKBH3} concludes.

\section{The black hole model}\label{LyCKBH}
The four-dimensional $\alpha'$-corrected Reissner--Nordstr\"om--anti-de Sitter (RN-AdS) black hole was given in~\cite{Cano2020,Pourhassan2024}. In spherical coordinates $(t,r,\theta,\varphi)$, its line element is
\begin{equation} 
ds^2 = N^2 f(r)dt^2 - \frac{dr^2}{f(r)} - r^2(d\theta^2 + \sin^2\theta d\varphi^2),
\end{equation}
with
\begin{equation}
N^2 = 1 + \alpha'\frac{p^2}{8r^4},
\end{equation}
\begin{equation}
f(r) = 1 - \frac{2M}{r} + \frac{r^2}{l^2} + \frac{p^2}{2r^2} - \alpha'\frac{p^2}{4r^4}\left[1 - \frac{3M}{2r} + \frac{11p^2}{40r^2}\right].
\end{equation}
Here $M$ is the black hole mass, $p$ is a constant related to the black hole charges, and $l$ is the AdS radius, which is related to the cosmological constant by $\Lambda = -3/l^2$. The position of the event horizon $r_h$ is determined by $f(r_h)=0$, taking the largest positive root, and the entropy of the thermodynamic system is
\begin{equation}
S = \pi r_h^{2}.
\end{equation}

The motion of a test particle in this spacetime is described by the Lagrangian
\begin{equation} 
\mathcal{L} = \frac{1}{2}\left(\frac{ds}{d\tau}\right)^{2} = \frac{1}{2} g_{\mu\nu}\dot{x}^{\mu}\dot{x}^{\nu},
\end{equation}
where $\dot{x}^{\mu} = \textbf{\textit{U}}$ is a four-velocity. The covariant generalized momentum is
\begin{equation} 
p_{\mu} = \frac{\partial\mathcal{L}}{\partial\dot{x}^{\mu}} = g_{\mu\nu}\dot{x}^{\nu}.
\end{equation}
Since the metric components are independent of $t$ and $\varphi$, these two coordinates are cyclic, and the associated momenta $p_t$ and $p_\varphi$ are conserved. They correspond to the energy $E$ and the angular momentum $L$ of the particle:
\begin{align}
p_t      &= N^2 f(r)\,\dot{t}        = E,\label{eq:6}\\
p_\varphi &= -r^2\sin^2\theta\,\dot{\varphi} = -L.
\end{align}

The Hamiltonian follows from the Lagrangian by a Legendre transformation:
\begin{equation}
K= \boldsymbol{U} \cdot \boldsymbol{p} - \mathcal{L} = \frac{1}{2} g^{\mu\nu} p_{\mu} p_{\nu}= \frac{1}{2} \left( \frac{E^2}{N^2 f(r)} - f(r) p_r^2 - \frac{p_\theta^2}{r^2} - \frac{L^2}{r^2 \sin^2 \theta} \right).
\end{equation}
A weak external magnetic field \cite{Wald1974} does not alter the background metric, yet it still affects the dynamics of charged particles. Accordingly, we take a test particle of charge $q$ placed in an asymptotically uniform magnetic field of strength $B$, aligned with the $z$-axis. In the Lorentz gauge, the electromagnetic four-potential $A^{\alpha}$ can be written as a linear combination of the timelike and spacelike axial Killing vectors, $\xi^{\alpha}_{(t)}$ and $\xi^{\alpha}_{(\varphi)}$ \cite{Abdujabbarov2013,Shaymatov2015,Tursunov2016,BenavidesGallego2019}:                   
\begin{equation}
A^\alpha = C_1 \xi^\alpha_{(t)} + C_2 \xi^\alpha_{(\varphi)}.
\end{equation}
Following the prescription of de Felice and Sorge \cite{deFelice2003}, we set $C_1 = 0$ and $C_2 = B/2$, so that only one covariant component of the potential survives,
\begin{equation}
A_{\varphi} = \frac{B}{2} g_{\varphi\varphi} = -\frac{B}{2} r^{2} \sin^{2}\theta.
\end{equation}
The Hamiltonian is
\begin{equation}
H = \frac{1}{2} g^{\mu\nu} (p_{\mu} - q A_{\mu}) (p_{\nu} - q A_{\nu})= \frac{1}{2} \left( \frac{E^2}{N^2 f(r)} - f(r) p_r^2 - \frac{p_\theta^2}{r^2} - \frac{\left( L - \frac{\beta}{2} r^2 \sin^2\theta \right)^2}{r^2 \sin^2\theta} \right),
\label{eq:12}
\end{equation}
with $\beta = qB$. The energy $E$ retains its form in Eq.~\eqref{eq:6}, but the angular momentum is modified by the magnetic field and becomes
\begin{equation}
L = r^{2}\sin^{2}\theta\dot{\varphi} + \frac{\beta}{2} r^{2}\sin^{2}\theta.
\end{equation}
The Hamiltonian~\eqref{eq:12} is cast in dimensionless form by measuring all quantities in units of the black hole mass $M$ and the particle mass $m$, through $B \to B/M$, $E \to mE$, $p_r \to mp_r$, $q \to mq$, $L \to mML$, $p_\theta \to mMp_\theta$ and $H \to m^2 H$, with $M=1$ in geometrized units.

Apart from $E$ and $L$, the Hamiltonian itself is a constant of motion, and for timelike trajectories it satisfies
 \begin{equation}
H = \frac{1}{2}.
 \end{equation}
 
\section{Construction of explicit symplectic integrators for $\alpha'$-corrected RN-AdS black hole spacetimes}\label{LyCKBH1}
With the external magnetic field present, the Hamiltonian~\eqref{eq:12} is non-integrable and may be chaotic. Distinguishing true chaos from numerical artifacts in long-time integrations demands a scheme whose error stays under control, symplectic integrators meet this demand. To construct an explicit symplectic algorithm, we split the Hamiltonian~\eqref{eq:12} into the following parts:
\begin{equation}
H = H_1 + H_2 + H_3 + H_4 + H_5 + H_6 + H_7 + H_8 + H_9,
\end{equation}
\begin{align}
H_1 &= \frac{1}{2}\left[\frac{E^2}{N^2 f(r)}-\frac{\left(L-\frac{\beta}{2}r^2\sin^2\theta\right)^2}{r^2\sin^2\theta}\right],\notag\\[8pt]
H_2 &= -\frac{1}{2}\,p_r^2,\notag\\[6pt]
H_3 &= \frac{M}{r}\,p_r^2,\notag\\[6pt]
H_4 &= -\frac{r^2}{2l^2}\,p_r^2,\notag\\[6pt]
H_5 &= -\frac{p^2}{4r^2}\,p_r^2,\notag\\[6pt]
H_6 &= \alpha'\frac{p^2}{8r^4}\,p_r^2,\notag\\[6pt]
H_7 &= -\alpha'\frac{3p^2M}{16r^5}\,p_r^2,\notag\\[6pt]
H_8 &= \alpha'\frac{11p^4}{320r^6}\,p_r^2,\notag\\[6pt]
H_9 &= -\frac{p_\theta^2}{2r^2}.
\label{eq:split}
\end{align}

Since $H_1$ depends only on $r$ and $\theta$ and not on the momenta, its canonical equations give $\dot r = 0$ and $\dot\theta = 0$, so $r$ and $\theta$ stay constant while $p_r$ and $p_\theta$ evolve with the proper time $\tau$:
\begin{align}
\frac{dp_r}{d\tau} &= -\frac{\partial H_1}{\partial r}, \notag\\[6pt]
\frac{dp_\theta}{d\tau} &= -\frac{\partial H_1}{\partial\theta}.
\end{align}
For the remaining sub-Hamiltonians, $H_2$ to $H_8$ are each a power of $r$ multiplied by $p_r^2$, while $H_9$ contains only $r$ and $p_\theta$. Their canonical equations are:
\begin{gather}
H_2:\ \frac{dr}{d\tau}=-p_r,\notag\\[8pt]
H_3:\ \frac{dr}{d\tau}=\frac{2M}{r}\,p_r,\quad
\frac{dp_r}{d\tau}=\frac{M}{r^{2}}\,p_r^{2},\notag\\[8pt]
H_4:\ \frac{dr}{d\tau}=-\frac{r^{2}}{l^{2}}\,p_r,\quad
\frac{dp_r}{d\tau}=\frac{r}{l^{2}}\,p_r^{2},\notag\\[8pt]
H_5:\ \frac{dr}{d\tau}=-\frac{p^{2}}{2r^{2}}\,p_r,\quad
\frac{dp_r}{d\tau}=-\frac{p^{2}}{2r^{3}}\,p_r^{2},\notag\\[8pt]
H_6:\ \frac{dr}{d\tau}=\frac{\alpha' p^{2}}{4r^{4}}\,p_r,\quad
\frac{dp_r}{d\tau}=\frac{\alpha' p^{2}}{2r^{5}}\,p_r^{2},\notag\\[8pt]
H_7:\ \frac{dr}{d\tau}=-\frac{3\alpha' p^{2}M}{8r^{5}}\,p_r,\quad
\frac{dp_r}{d\tau}=-\frac{15\alpha' p^{2}M}{16r^{6}}\,p_r^{2},\notag\\[8pt]
H_8:\ \frac{dr}{d\tau}=\frac{11\alpha' p^{4}}{160r^{6}}\,p_r,\quad
\frac{dp_r}{d\tau}=\frac{33\alpha' p^{4}}{160r^{7}}\,p_r^{2},\notag\\[8pt]
H_9:\ \frac{d\theta}{d\tau}=-\frac{p_\theta}{r^{2}},\quad
\frac{dp_r}{d\tau}=-\frac{p_\theta^{2}}{r^{3}}
\label{eq:eom}
\end{gather}
These equations can all be solved analytically. Starting from the initial values $(r_0,\theta_0,p_{r0},p_{\theta0})$ at proper time $\tau_0$, the state $(r,\theta,p_r,p_\theta)$ after a proper-time interval $\tau$ is
\begin{align}
H_1:\ & p_r(\tau)=p_{r0}+\tau\left(-\frac{\partial H_1}{\partial r}\right),\quad
p_\theta(\tau)=p_{\theta0}+\tau\left(-\frac{\partial H_1}{\partial \theta}\right)\notag\\[8pt]
H_2:\ & r(\tau)=r_0-p_{r0}\,\tau\notag\\[8pt]
H_3:\ & r(\tau)=r_0\left(1+\frac{3M p_{r0}\tau}{r_0^{2}}\right)^{2/3},\quad
p_r(\tau)=p_{r0}\left(1+\frac{3M p_{r0}\tau}{r_0^{2}}\right)^{1/3}\notag\\[8pt]
H_4:\ & r(\tau)=r_0\exp\!\left(-\frac{p_{r0}r_0\tau}{l^{2}}\right),\quad
p_r(\tau)=p_{r0}\exp\!\left(\frac{p_{r0}r_0\tau}{l^{2}}\right)\notag\\[8pt]
H_5:\ & r(\tau)=\left(r_0^{2}-\frac{p^{2}p_{r0}\tau}{r_0}\right)^{1/2},\quad
p_r(\tau)=\frac{p_{r0}}{r_0}\left(r_0^{2}-\frac{p^{2}p_{r0}\tau}{r_0}\right)^{1/2}\notag\\[8pt]
H_6:\ & r(\tau)=\left(r_0^{3}+\frac{3\alpha' p^{2}p_{r0}\tau}{4r_0^{2}}\right)^{1/3},\quad
p_r(\tau)=\frac{p_{r0}}{r_0^{2}}\left(r_0^{3}+\frac{3\alpha' p^{2}p_{r0}\tau}{4r_0^{2}}\right)^{2/3}\notag\\[8pt]
H_7:\ & r(\tau)=\left(r_0^{7/2}-\frac{21\alpha' p^{2}M p_{r0}\tau}{16r_0^{5/2}}\right)^{2/7},\quad
p_r(\tau)=\frac{p_{r0}}{r_0^{5/2}}\left(r_0^{7/2}-\frac{21\alpha' p^{2}M p_{r0}\tau}{16r_0^{5/2}}\right)^{5/7}\notag\\[8pt]
H_8:\ & r(\tau)=\left(r_0^{4}+\frac{11\alpha' p^{4}p_{r0}\tau}{40r_0^{3}}\right)^{1/4},\quad
p_r(\tau)=\frac{p_{r0}}{r_0^{3}}\left(r_0^{4}+\frac{11\alpha' p^{4}p_{r0}\tau}{40r_0^{3}}\right)^{3/4}\notag\\[8pt]
H_9:\ & \theta(\tau)=\theta_0-\frac{p_{\theta0}}{r_0^{2}}\,\tau,\quad
p_r(\tau)=p_{r0}-\frac{p_{\theta0}^{2}}{r_0^{3}}\,\tau
\label{eq:solutions}
\end{align}
Since the analytical solution of every sub-Hamiltonian is an explicit function of $\tau$, the flow of $H$ over a step $h$ can be approximated by a symmetric composition of the nine solution operators. Denoting by $\mathcal{H}_i(\tau)$ ($i=1,2,\dots,9$) the operator that advances the state by a proper-time interval $\tau$ under $H_i$, a second-order explicit symplectic integrator $S_2^{H}(h)$ is
\begin{align}
		S_{2}^{H}(h)=\;&H_{9}\!\left(\tfrac{h}{2}\right)\circ H_{8}\!\left(\tfrac{h}{2}\right)\circ H_{7}\!\left(\tfrac{h}{2}\right)\circ H_{6}\!\left(\tfrac{h}{2}\right)\circ H_{5}\!\left(\tfrac{h}{2}\right)\circ H_{4}\!\left(\tfrac{h}{2}\right)\notag\\
		&\circ H_{3}\!\left(\tfrac{h}{2}\right)\circ H_{2}\!\left(\tfrac{h}{2}\right)\circ H_{1}(h)\circ H_{2}\!\left(\tfrac{h}{2}\right)\circ H_{3}\!\left(\tfrac{h}{2}\right)\notag\\
		&\circ H_{4}\!\left(\tfrac{h}{2}\right)\circ H_{5}\!\left(\tfrac{h}{2}\right)\circ H_{6}\!\left(\tfrac{h}{2}\right)\circ H_{7}\!\left(\tfrac{h}{2}\right)\circ H_{8}\!\left(\tfrac{h}{2}\right)\circ H_{9}\!\left(\tfrac{h}{2}\right).
\end{align}

The explicit iteration of $S_2^{\mathcal{H}}(h)$ is as follows:
{\small\setlength{\jot}{2pt}
	\begin{align}
\theta^{(9)} &= \theta_0-\frac{h}{2}\frac{p_{\theta0}}{r_0^{2}}, &
	p_r^{(9)} &= p_{r0}-\frac{h}{2}\frac{p_{\theta0}^{2}}{r_0^{3}},\notag\\
r^{(8)} &= \left[r_0^{4}+\frac{11\alpha' p^{4}p_r^{(9)}}{40r_0^{3}}\frac{h}{2}\right]^{\frac14}, &
	p_r^{(8)} &= \frac{p_r^{(9)}}{r_0^{3}}\left[r_0^{4}+\frac{11\alpha' p^{4}p_r^{(9)}}{40r_0^{3}}\frac{h}{2}\right]^{\frac34},\notag\\
r^{(7)} &= \left[\left(r^{(8)}\right)^{\frac72}-\frac{21\alpha' p^{2}Mp_r^{(8)}}{16\left(r^{(8)}\right)^{\frac52}}\frac{h}{2}\right]^{\frac27}, &
	p_r^{(7)} &= \frac{p_r^{(8)}}{\left(r^{(8)}\right)^{\frac52}}\left[\left(r^{(8)}\right)^{\frac72}-\frac{21\alpha' p^{2}Mp_r^{(8)}}{16\left(r^{(8)}\right)^{\frac52}}\frac{h}{2}\right]^{\frac57},\notag\\
r^{(6)} &= \left[\left(r^{(7)}\right)^{3}+\frac{3\alpha' p^{2}p_r^{(7)}}{4\left(r^{(7)}\right)^{2}}\frac{h}{2}\right]^{\frac13}, &
	p_r^{(6)} &= \frac{p_r^{(7)}}{\left(r^{(7)}\right)^{2}}\left[\left(r^{(7)}\right)^{3}+\frac{3\alpha' p^{2}p_r^{(7)}}{4\left(r^{(7)}\right)^{2}}\frac{h}{2}\right]^{\frac23},\notag\\
r^{(5)} &= \left[\left(r^{(6)}\right)^{2}-\frac{p^{2}p_r^{(6)}}{r^{(6)}}\frac{h}{2}\right]^{\frac12}, &
	p_r^{(5)} &= \frac{p_r^{(6)}}{r^{(6)}}\left[\left(r^{(6)}\right)^{2}-\frac{p^{2}p_r^{(6)}}{r^{(6)}}\frac{h}{2}\right]^{\frac12},\notag\\
r^{(4)} &= r^{(5)}\exp\!\left(-\frac{p_r^{(5)}r^{(5)}}{l^{2}}\frac{h}{2}\right), &
	p_r^{(4)} &= p_r^{(5)}\exp\!\left(\frac{p_r^{(5)}r^{(5)}}{l^{2}}\frac{h}{2}\right),\notag\\
r^{(3)} &= r^{(4)}\left[1+\frac{3Mp_r^{(4)}}{\left(r^{(4)}\right)^{2}}\frac{h}{2}\right]^{\frac23}, &
	p_r^{(3)} &= p_r^{(4)}\left[1+\frac{3Mp_r^{(4)}}{\left(r^{(4)}\right)^{2}}\frac{h}{2}\right]^{\frac13},\notag\\
r^{(2)} &= r^{(3)}-p_r^{(3)}\frac{h}{2}, &
	p_r^{(1)} &= p_r^{(3)}+h\,P_r\!\left(r^{(2)},\theta^{(9)}\right),\notag\\
p_{\theta1} &= p_{\theta0}+h\,P_\theta\!\left(r^{(2)},\theta^{(9)}\right), &
	\tilde r^{(2)} &= r^{(2)}-p_r^{(1)}\frac{h}{2},\notag\\
\tilde r^{(3)} &= \tilde r^{(2)}\left[1+\frac{3Mp_r^{(1)}}{\left(\tilde r^{(2)}\right)^{2}}\frac{h}{2}\right]^{\frac23}, &
	\tilde p_r^{(3)} &= p_r^{(1)}\left[1+\frac{3Mp_r^{(1)}}{\left(\tilde r^{(2)}\right)^{2}}\frac{h}{2}\right]^{\frac13},\notag\\
\tilde r^{(4)} &= \tilde r^{(3)}\exp\!\left(-\frac{\tilde p_r^{(3)}\tilde r^{(3)}}{l^{2}}\frac{h}{2}\right), &
	\tilde p_r^{(4)} &= \tilde p_r^{(3)}\exp\!\left(\frac{\tilde p_r^{(3)}\tilde r^{(3)}}{l^{2}}\frac{h}{2}\right),\notag\\
\tilde r^{(5)} &= \left[\left(\tilde r^{(4)}\right)^{2}-\frac{p^{2}\tilde p_r^{(4)}}{\tilde r^{(4)}}\frac{h}{2}\right]^{\frac12}, &
	\tilde p_r^{(5)} &= \frac{\tilde p_r^{(4)}}{\tilde r^{(4)}}\left[\left(\tilde r^{(4)}\right)^{2}-\frac{p^{2}\tilde p_r^{(4)}}{\tilde r^{(4)}}\frac{h}{2}\right]^{\frac12},\notag\\
\tilde r^{(6)} &= \left[\left(\tilde r^{(5)}\right)^{3}+\frac{3\alpha' p^{2}\tilde p_r^{(5)}}{4\left(\tilde r^{(5)}\right)^{2}}\frac{h}{2}\right]^{\frac13}, &
	\tilde p_r^{(6)} &= \frac{\tilde p_r^{(5)}}{\left(\tilde r^{(5)}\right)^{2}}\left[\left(\tilde r^{(5)}\right)^{3}+\frac{3\alpha' p^{2}\tilde p_r^{(5)}}{4\left(\tilde r^{(5)}\right)^{2}}\frac{h}{2}\right]^{\frac23},\notag\\
\tilde r^{(7)} &= \left[\left(\tilde r^{(6)}\right)^{\frac72}-\frac{21\alpha' p^{2}M\tilde p_r^{(6)}}{16\left(\tilde r^{(6)}\right)^{\frac52}}\frac{h}{2}\right]^{\frac27}, &
	\tilde p_r^{(7)} &= \frac{\tilde p_r^{(6)}}{\left(\tilde r^{(6)}\right)^{\frac52}}\left[\left(\tilde r^{(6)}\right)^{\frac72}-\frac{21\alpha' p^{2}M\tilde p_r^{(6)}}{16\left(\tilde r^{(6)}\right)^{\frac52}}\frac{h}{2}\right]^{\frac57},\notag\\
r_1 &= \left[\left(\tilde r^{(7)}\right)^{4}+\frac{11\alpha' p^{4}\tilde p_r^{(7)}}{40\left(\tilde r^{(7)}\right)^{3}}\frac{h}{2}\right]^{\frac14}, &
	\tilde p_r^{(8)} &= \frac{\tilde p_r^{(7)}}{\left(\tilde r^{(7)}\right)^{3}}\left[\left(\tilde r^{(7)}\right)^{4}+\frac{11\alpha' p^{4}\tilde p_r^{(7)}}{40\left(\tilde r^{(7)}\right)^{3}}\frac{h}{2}\right]^{\frac34},\notag\\
p_{r1} &= \tilde p_r^{(8)}-\frac{h}{2}\frac{p_{\theta1}^{2}}{r_1^{3}}, &
	\theta_1 &= \theta^{(9)}-\frac{h}{2}\frac{p_{\theta1}}{r_1^{2}}.
\label{eq:iteration}
\end{align}}
Using Yoshida's composition method~\cite{Yoshida1990}, a fourth-order integrator is obtained from three second-order ones:
\begin{equation}
S_4^{H}(h)=S_2^{H}(\gamma h)\circ S_2^{H}(\delta h)\circ S_2^{H}(\gamma h),
\end{equation}
with $\gamma=1/(2-\sqrt[3]{2})$ and $\delta=1-2\gamma$.

\begin{figure}[!tbp]
	\centering
	\begin{subfigure}{0.42\textwidth}
		\centering
		\includegraphics[width=\linewidth]{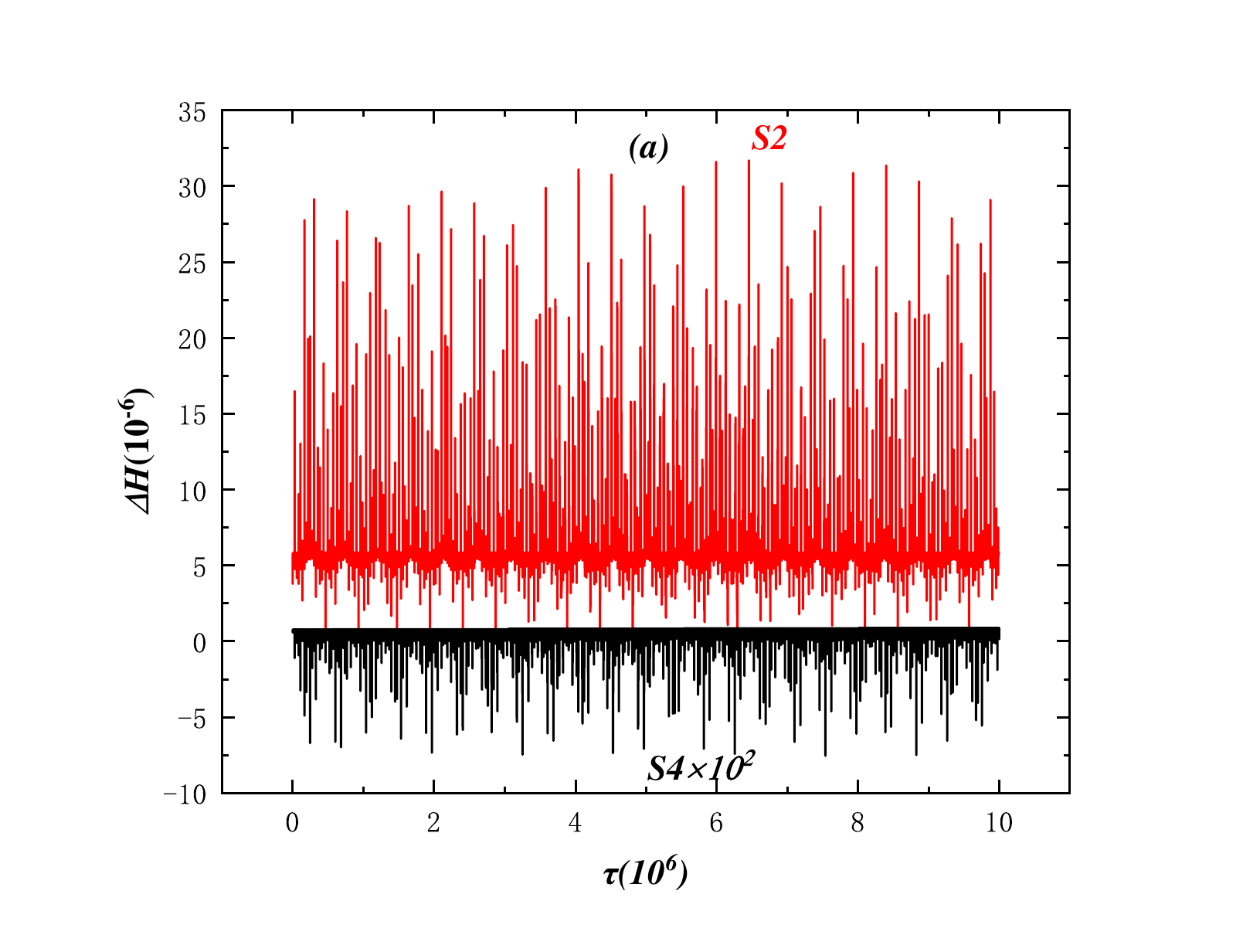}
	\end{subfigure}
	\hfill
	\begin{subfigure}{0.42\textwidth}
		\centering
		\includegraphics[width=\linewidth]{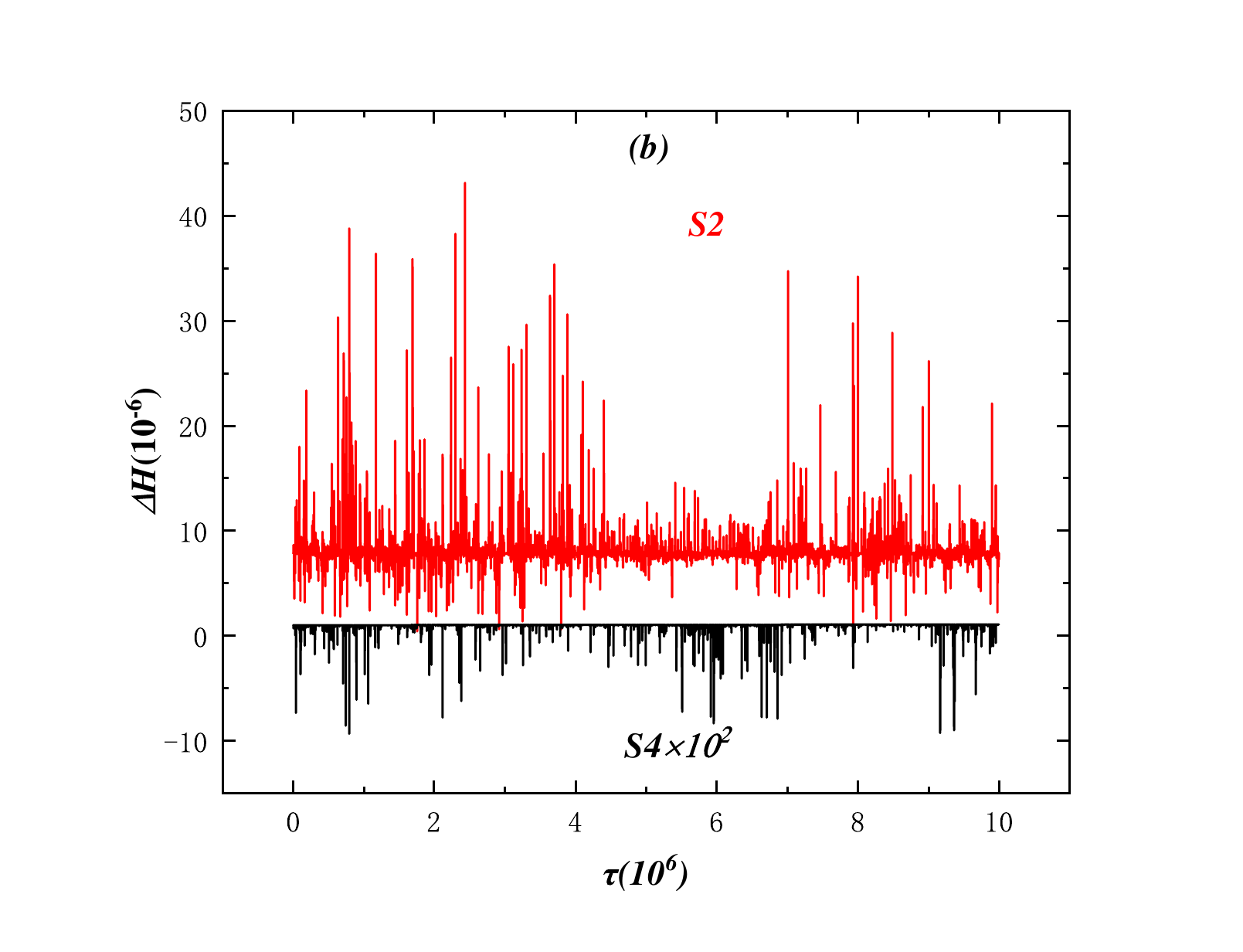}
	\end{subfigure}
	
	\vspace{0.5em}
	
	\begin{subfigure}{0.42\textwidth}
		\centering
		\includegraphics[width=\linewidth]{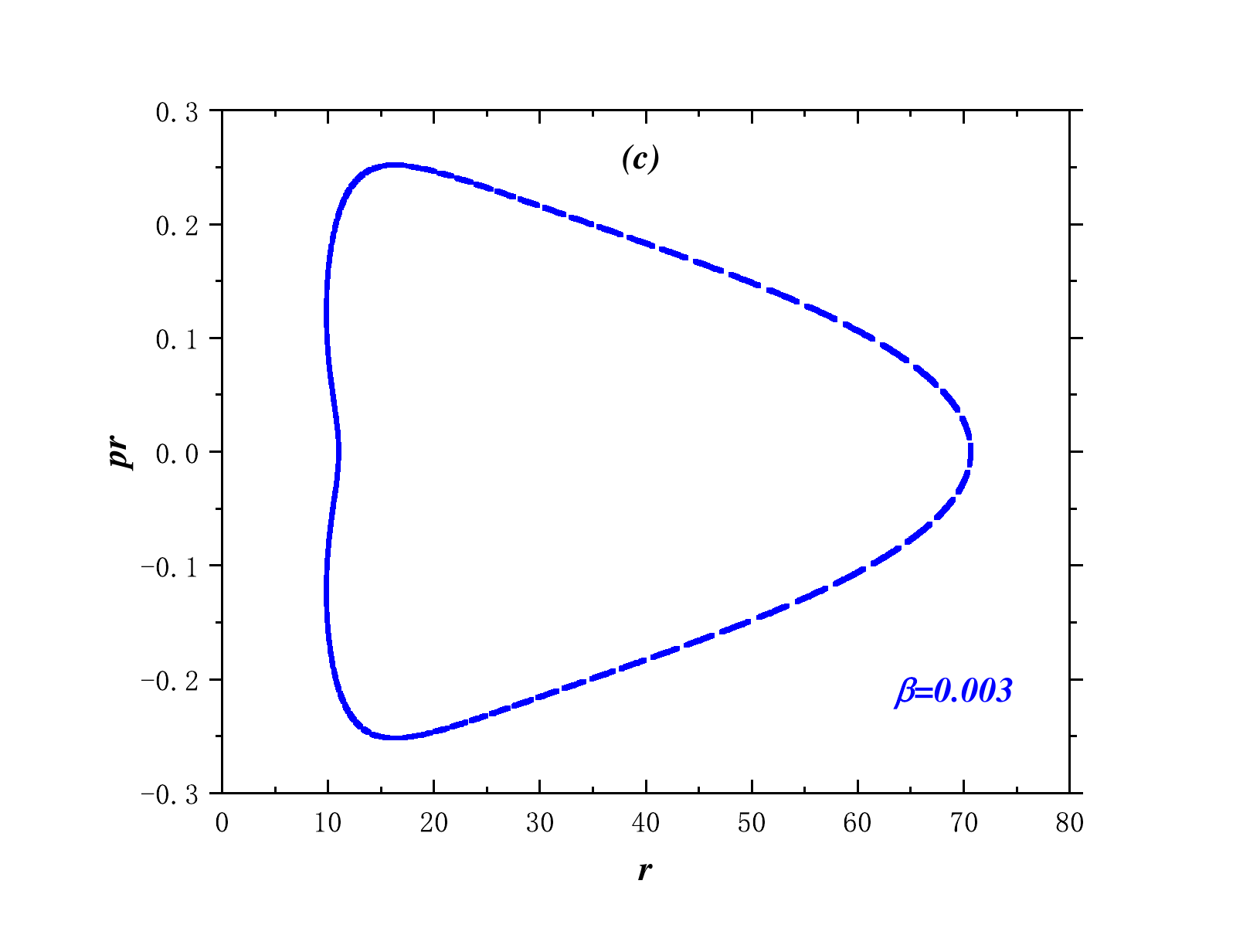}
	\end{subfigure}
	\hfill
	\begin{subfigure}{0.42\textwidth}
		\centering
		\includegraphics[width=\linewidth]{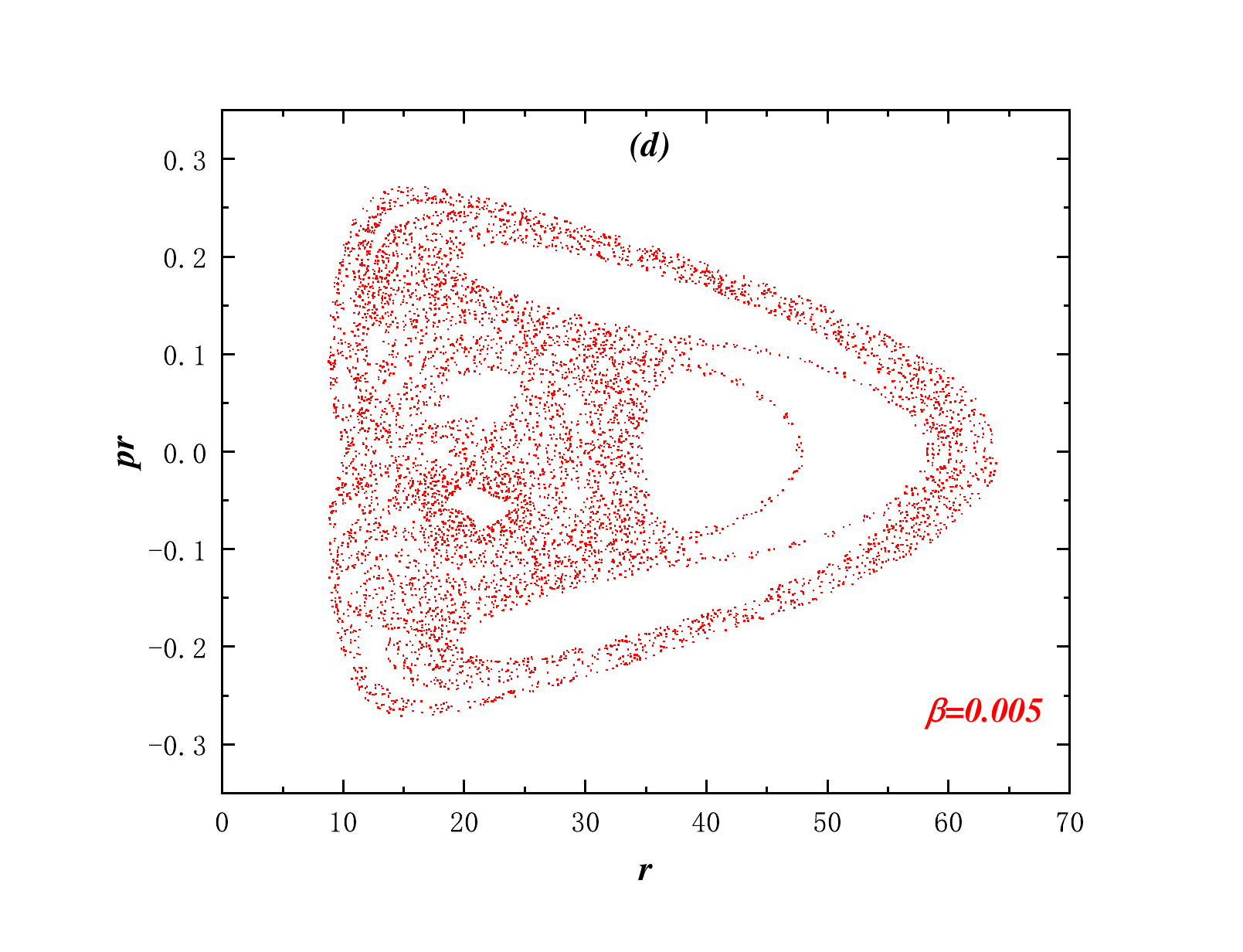}
	\end{subfigure}

\caption{Hamiltonian error $\Delta H=2H-1$ of $S_2^{\mathcal{H}}$ (red) and $S_4^{\mathcal{H}}$ (black, multiplied by $10^{2}$) versus the proper time $\tau$ for a regular orbit (a) and a chaotic orbit (b), with the corresponding Poincar\'e sections on $\theta=\pi/2$ in (c) and (d). The orbits have $\beta=0.003$ (a, c) and $\beta=0.005$ (b, d); the other parameters are $E=0.995$, $L=4.6$, $l=560$, $p=1$, with $r=11$ and integration time $\tau=10^{7}$.}
\label{fig:1}
\end{figure}

To check that the integrators remain reliable for both regular and chaotic motion, we integrate two orbits that differ only in $\beta$ and monitor the Hamiltonian error. Figs.~\ref{fig:1}(a) and~\ref{fig:1}(b) show that for both orbits the errors of $S_2^{H}$ and $S_4^{H}$ oscillate within a bounded range. At the same step size the error of $S_4^{H}$ is clearly smaller than that of $S_2^{H}$. Whether each orbit is regular or chaotic is determined here from its Poincar\'e section; the FLI is introduced in the next section. A section records the points at which an orbit crosses the equatorial plane $\theta=\pi/2$ with $p_\theta<0$ (that is, with $\dot\theta>0$), plotted in the $(r,p_r)$ plane. A regular orbit stays on an invariant torus, so its points lie on a smooth closed curve, whereas a chaotic orbit is not confined to an invariant torus, so its points are scattered irregularly over an extended region. In Fig.~\ref{fig:1}(c), with $\beta=0.003$, the points form a closed curve, indicating regular motion. In Fig.~\ref{fig:1}(d), with $\beta=0.005$, the points fill an extended region, indicating chaotic motion. A non-symplectic integrator accumulates a long-term energy error, which may drive a regular orbit off its invariant torus and produce scattered points that look chaotic. In Fig.~\ref{fig:1}(b), however, the Hamiltonian error of the chaotic orbit remains bounded. The scattered points in Fig.~\ref{fig:1}(d) therefore reflect the dynamics of the system itself rather than numerical error. Since $S_4^{H}$ is more accurate at the same step size, we use it in all the following calculations. Unless otherwise stated, the step size is $h=1$ in all calculations; the only exception is Figs.~\ref{fig:7} and~\ref{fig:8}, where $h=0.1$ is used.

\section{Dynamics of the charged particle}\label{LyCKBH2}
\begin{figure}[!tbp]
	\centering
	\begin{subfigure}{0.42\textwidth}
		\centering
		\includegraphics[width=\linewidth]{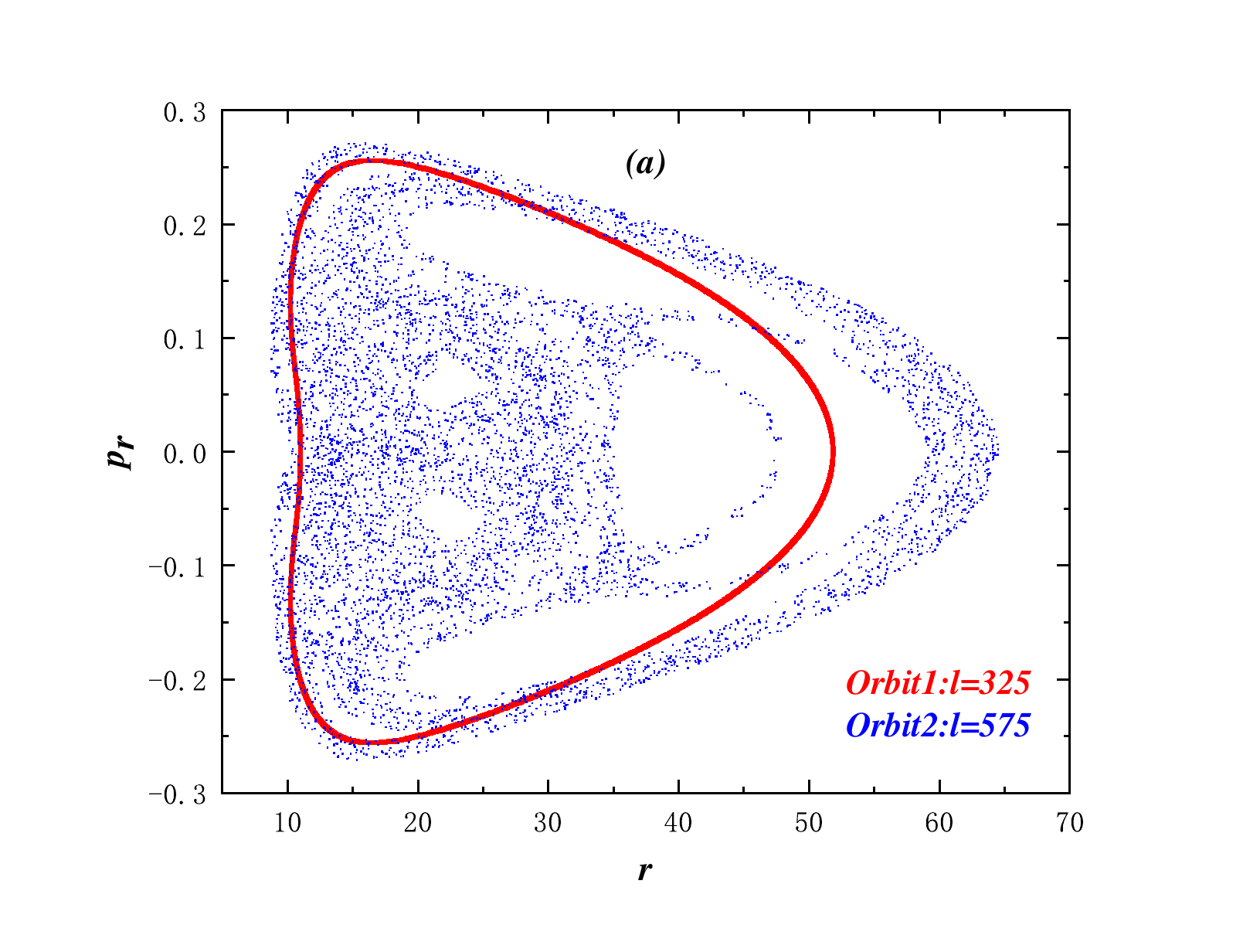}
	\end{subfigure}
	\hfill
	\begin{subfigure}{0.42\textwidth}
		\centering
		\includegraphics[width=\linewidth]{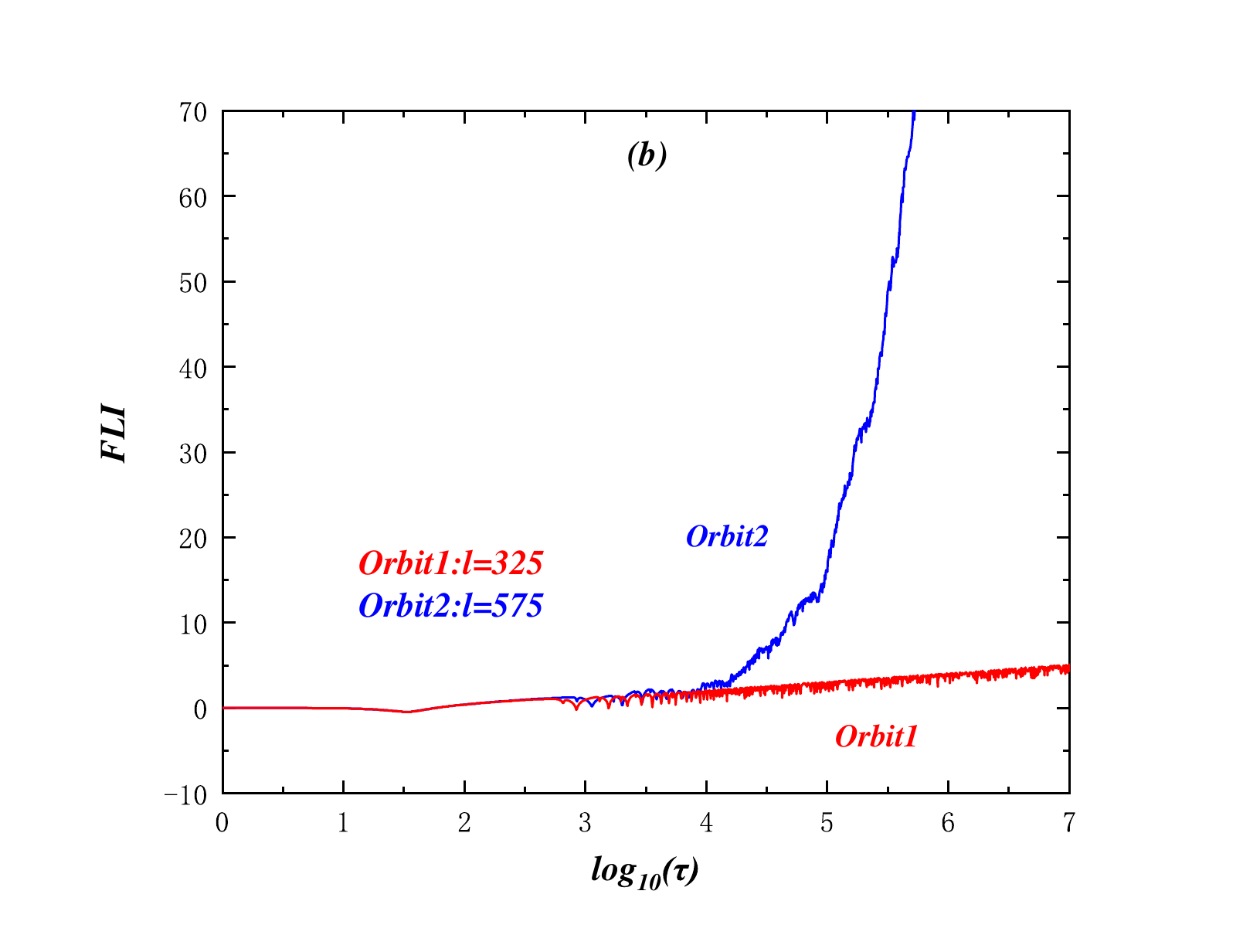}
	\end{subfigure}
\caption{(a) Poincar\'e sections in the $(r,p_r)$ plane on $\theta=\pi/2$ for two representative orbits with $l=325$ (Orbit 1) and $l=575$ (Orbit 2). (b) FLIs of the two orbits versus the proper time $\tau$. The other parameters are $E=0.995$, $L=4.6$, $\beta=0.005$, $p=1$, with $r=11$ and integration time $\tau=10^{7}$.}
	\label{fig:2}
\end{figure}

Whether the orbit of a charged particle around this black hole is chaotic can be judged by several methods, such as Poincar\'e sections, Lyapunov exponents and the fast Lyapunov indicator (FLI). Poincar\'e sections have already been used above, so only the FLI needs to be introduced here. It is defined as $\mathrm{FLI}=\log_{10}[d(\tau)/d(0)]$, where $d(0)$ and $d(\tau)$ are the distances between two nearby orbits at the initial time and at proper time $\tau$. For a regular orbit the distance $d(\tau)$ grows linearly, so the FLI grows only logarithmically with time, whereas for a chaotic orbit $d(\tau)$ grows exponentially, so the FLI grows linearly with $\tau$. The FLI is not limited to four-dimensional phase space and gives a quantitative criterion, which complements the visual judgment from Poincar\'e sections. We fix the string-correction parameter at $\alpha'=1$ throughout this paper. This is in line with the thermodynamic analysis of this black hole, where $\alpha'$ keeps the final temperature of the outer horizon from vanishing but does not change the critical mass~\cite{Pourhassan2024}.
Fig.~\ref{fig:2} applies both indicators to two orbits that differ only in the AdS radius $l$. In Fig.~\ref{fig:2}(a), the points of Orbit 1 with $l=325$ lie on a closed curve, while those of Orbit 2 with $l=575$ fill an extended region. In Fig.~\ref{fig:2}(b), the FLI of Orbit 1 grows slowly and that of Orbit 2 rises rapidly. Both indicators therefore give the same result: Orbit 1 is regular and Orbit 2 is chaotic.
\begin{figure}[!tbp]
	\centering
	\begin{subfigure}{0.42\textwidth}
		\centering
		\includegraphics[width=\linewidth]{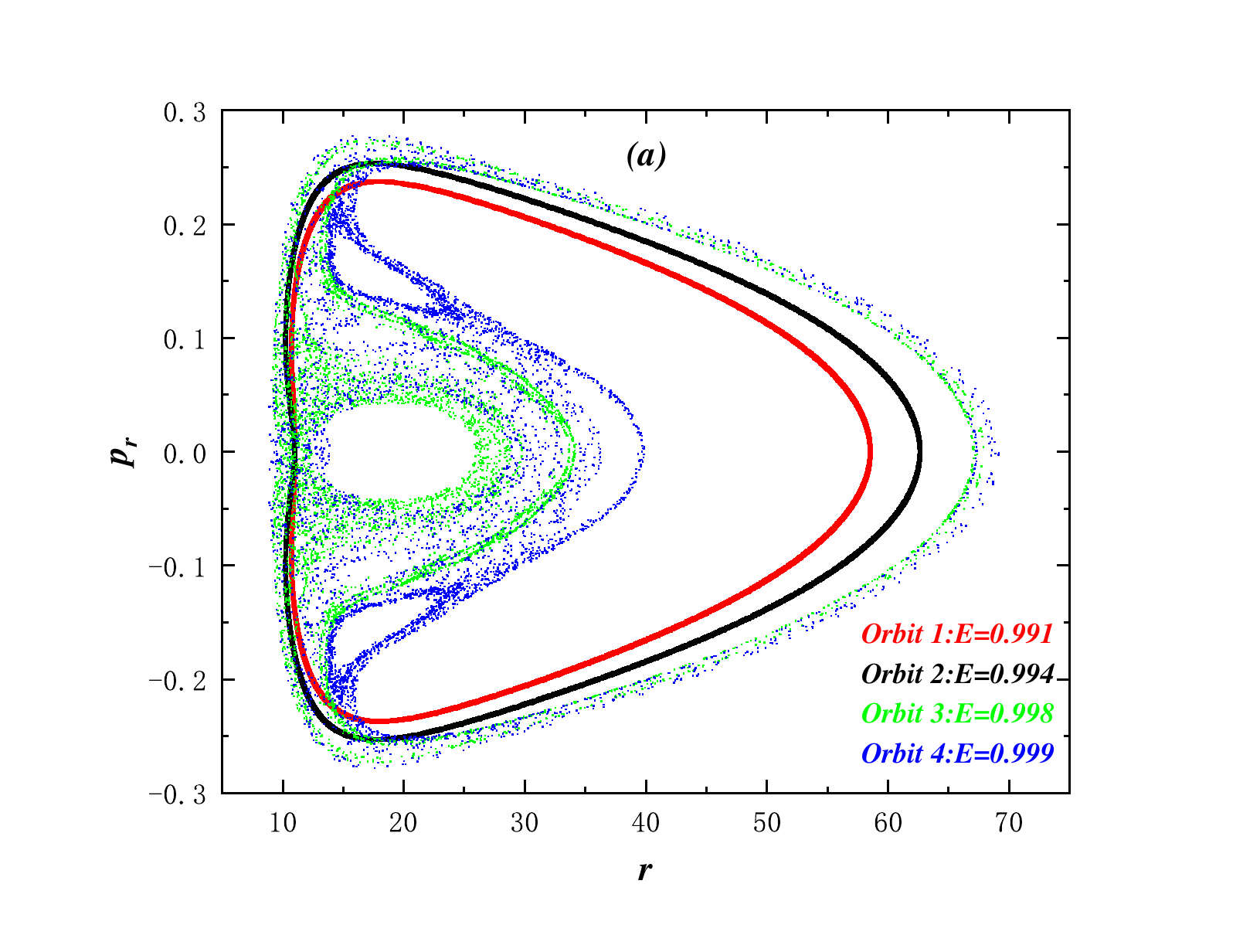}
	\end{subfigure}
	\hfill
	\begin{subfigure}{0.42\textwidth}
		\centering
		\includegraphics[width=\linewidth]{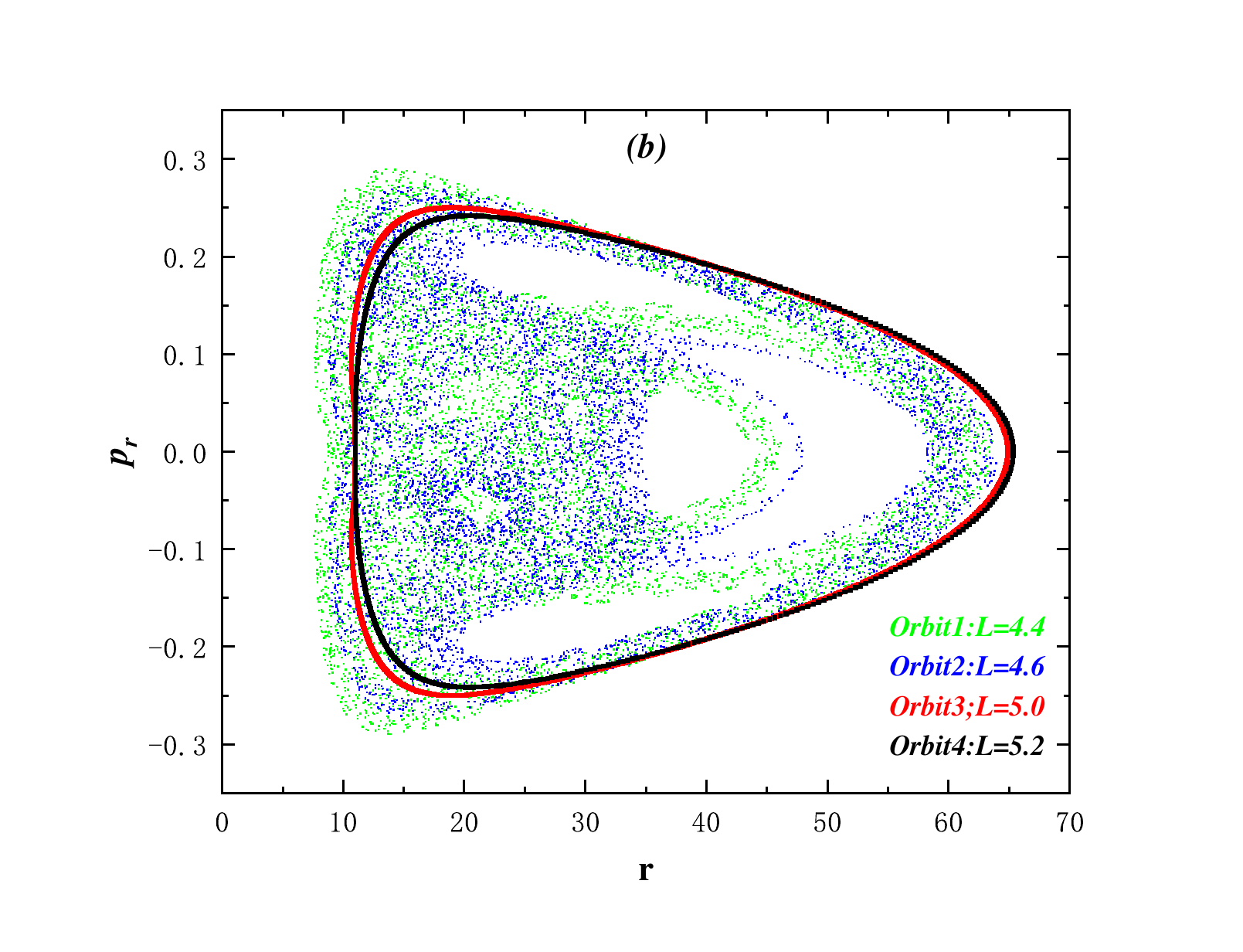}
	\end{subfigure}
	
	\vspace{0.5em}
	
	\begin{subfigure}{0.42\textwidth}
		\centering
		\includegraphics[width=\linewidth]{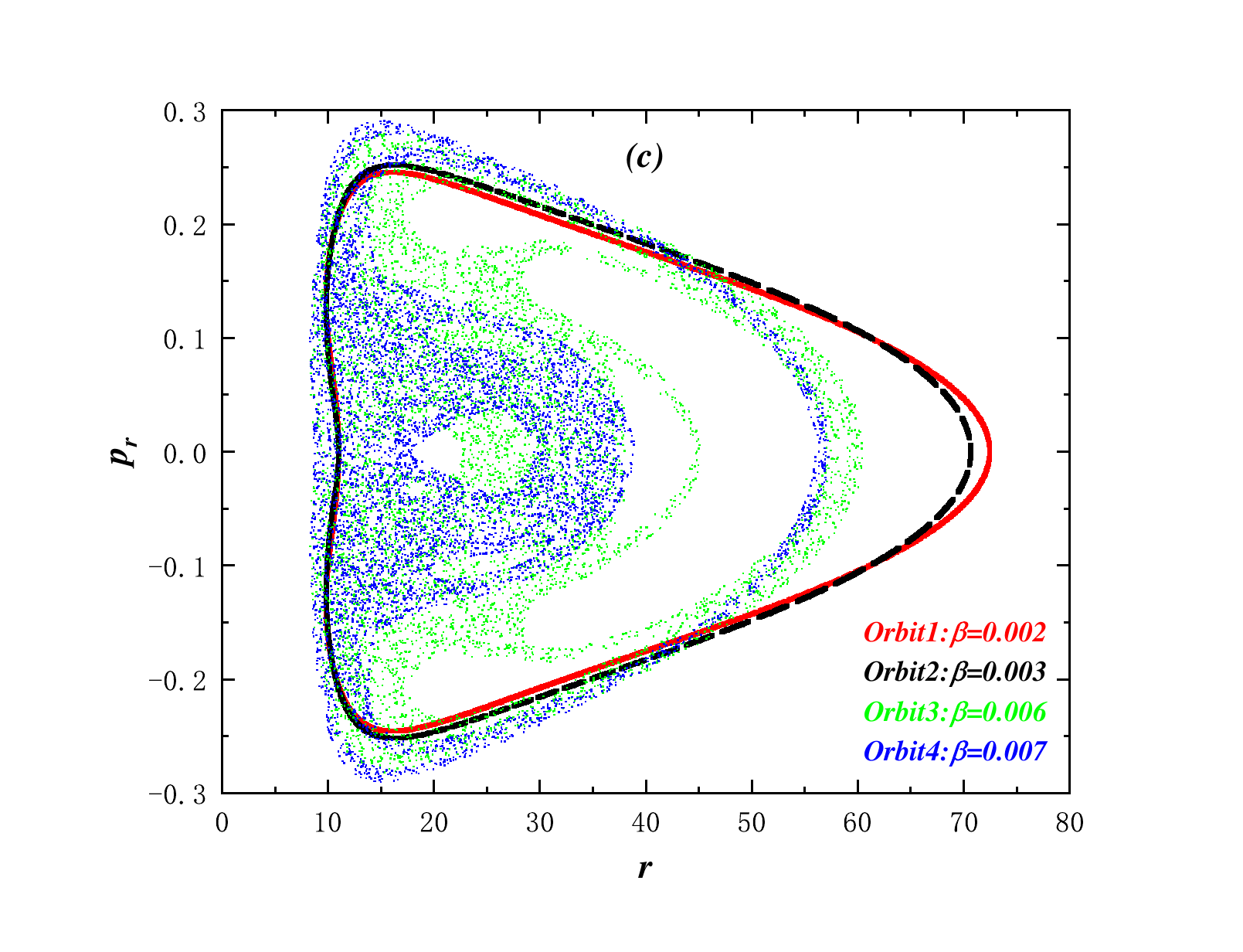}
	\end{subfigure}
	\hfill
	\begin{subfigure}{0.42\textwidth}
		\centering
		\includegraphics[width=\linewidth]{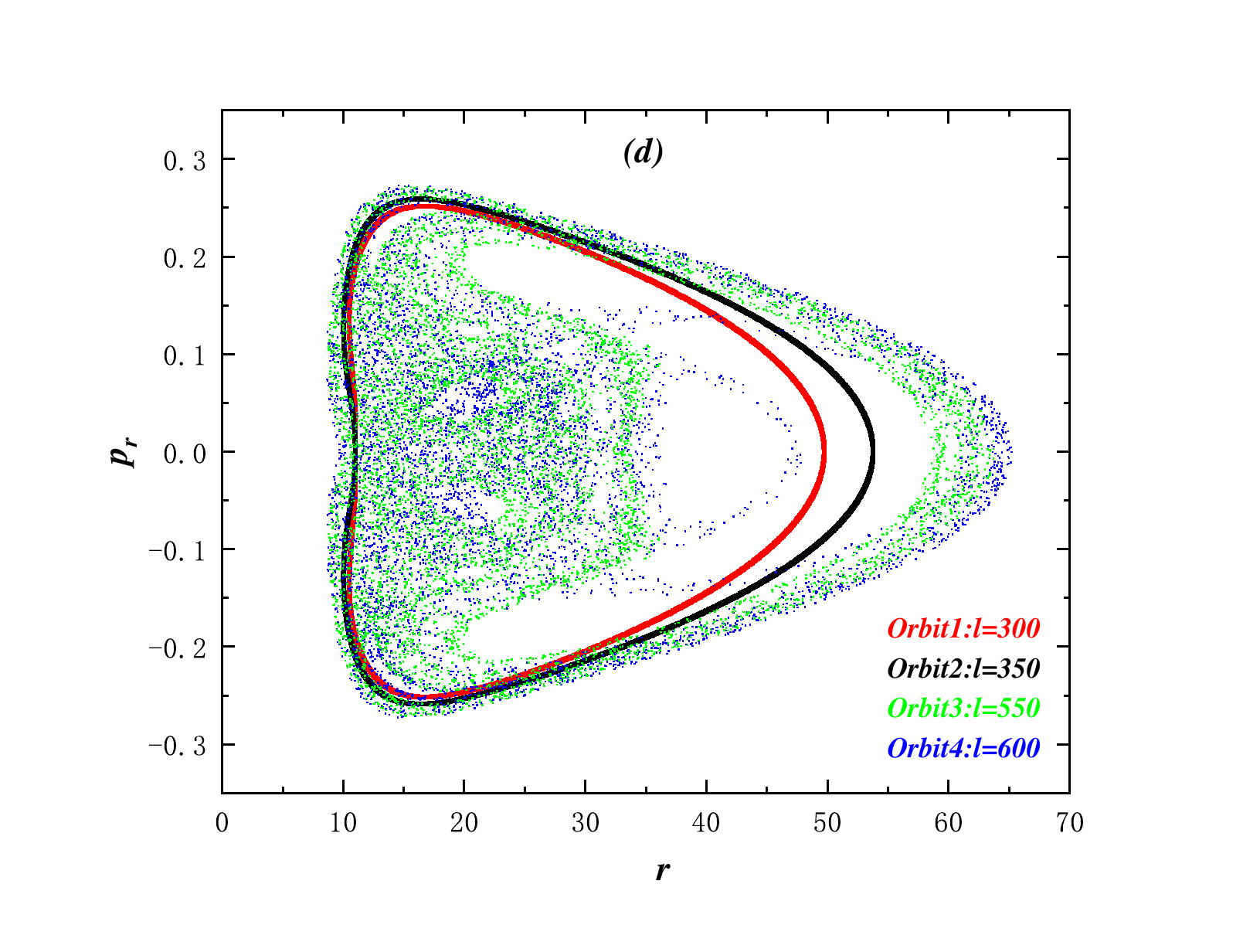}
	\end{subfigure}
	
    \vspace{0.5em}

    \begin{subfigure}{0.42\textwidth}
	\centering
	\includegraphics[width=\linewidth]{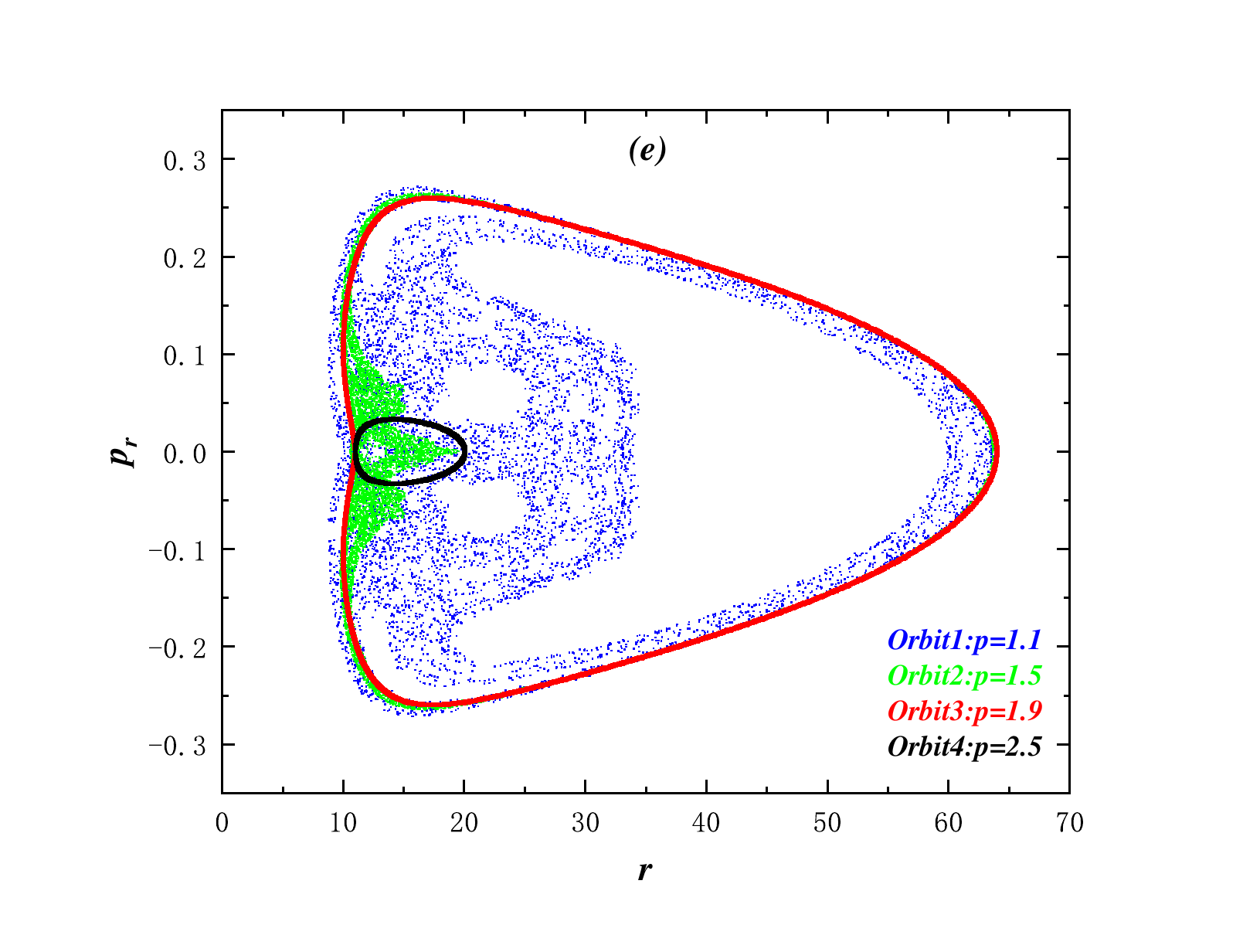}
    \end{subfigure}
	
   \caption{Poincar\'e sections on $\theta=\pi/2$ for orbits with different parameters. Here, each panel contains four different orbits. (a) $L=4.6$, $\beta=5\times10^{-3}$, $l=560$ and $p=2$. (b) $E=0.995$, $\beta=5\times10^{-3}$, $l=560$ and $p=1$. (c) $E=0.995$, $L=4.6$, $l=560$ and $p=1$. (d) $E=0.995$, $L=4.6$, $\beta=5\times10^{-3}$ and $p=1$. (e) $E=0.995$, $L=4.6$, $\beta=5\times10^{-3}$ and $l=560$. The integration time is $\tau=10^{7}$.} 
	\label{fig:3}
\end{figure}	

\subsection{The impact of a single parameter}\label{bufen1}

To understand how the parameters control the transition between regular and chaotic motion, this section analyzes the influence of $E$, $L$, $\beta$, $l$ and $p$ on the dynamics of the charged particle. In each case only one parameter is varied while the others are fixed, and four representative orbits, labeled Orbit 1 to Orbit 4, are chosen. All orbits start from $r=11$, $\theta=\pi/2$ and $p_{r}=0$, with $p_{\theta}$ obtained by setting $H=1/2$ in Eq.~\eqref{eq:12}.
 
We first consider the energy $E$. With $L=4.6$, $\beta=5\times10^{-3}$, $l=560$ and $p=2$, $E$ is varied in the range $[0.990,0.999]$, and the four orbits have $E=0.991$, $0.994$, $0.998$ and $0.999$. The Poincar\'e sections in Fig.~\ref{fig:3}(a) show that Orbits 1 and 2 are regular, while Orbits 3 and 4 are chaotic. The system therefore moves from order to chaos as $E$ increases. For the angular momentum, we fix $E=0.995$, $\beta=5\times10^{-3}$, $l=560$ and $p=1$ and vary $L$ in $[4.2,5.2]$. Fig.~\ref{fig:3}(b) gives the orbits with $L=4.4$, $4.6$, $5.0$ and $5.2$. The first two are chaotic and the last two are regular, so the effect of $L$ is opposite to that of $E$: a larger $L$ makes the motion more regular. The effect of the magnetic parameter is shown in Fig.~\ref{fig:3}(c), with $E=0.995$, $L=4.6$, $l=560$, $p=1$ and $\beta=2\times10^{-3}$, $3\times10^{-3}$, $6\times10^{-3}$ and $7\times10^{-3}$. The motion is regular for the two smaller values of $\beta$ and chaotic for the two larger ones. A stronger magnetic field thus drives the system from order to chaos. Fig.~\ref{fig:3}(d) examines the AdS radius. We take $E=0.995$, $L=4.6$, $\beta=5\times10^{-3}$ and $p=1$, and let $l$ vary in $[300,800]$. The orbits with $l=300$ and $350$ are regular, whereas those with $l=550$ and $600$ are chaotic, so increasing $l$ also leads from order to chaos. Finally, Fig.~\ref{fig:3}(e) shows the effect of $p$, with $E=0.995$, $L=4.6$, $\beta=5\times10^{-3}$ and $l=560$, and $p\in[1.0,2.6]$. The orbits with $p=1.1$ and $1.5$ are chaotic, while those with $p=1.9$ and $2.5$ are regular. Unlike $E$, $\beta$ and $l$, an increase in $p$ moves the motion from chaos to order.
\begin{figure}[!tbp]
	\centering
	\begin{subfigure}{0.42\textwidth}
		\centering
		\includegraphics[width=\linewidth]{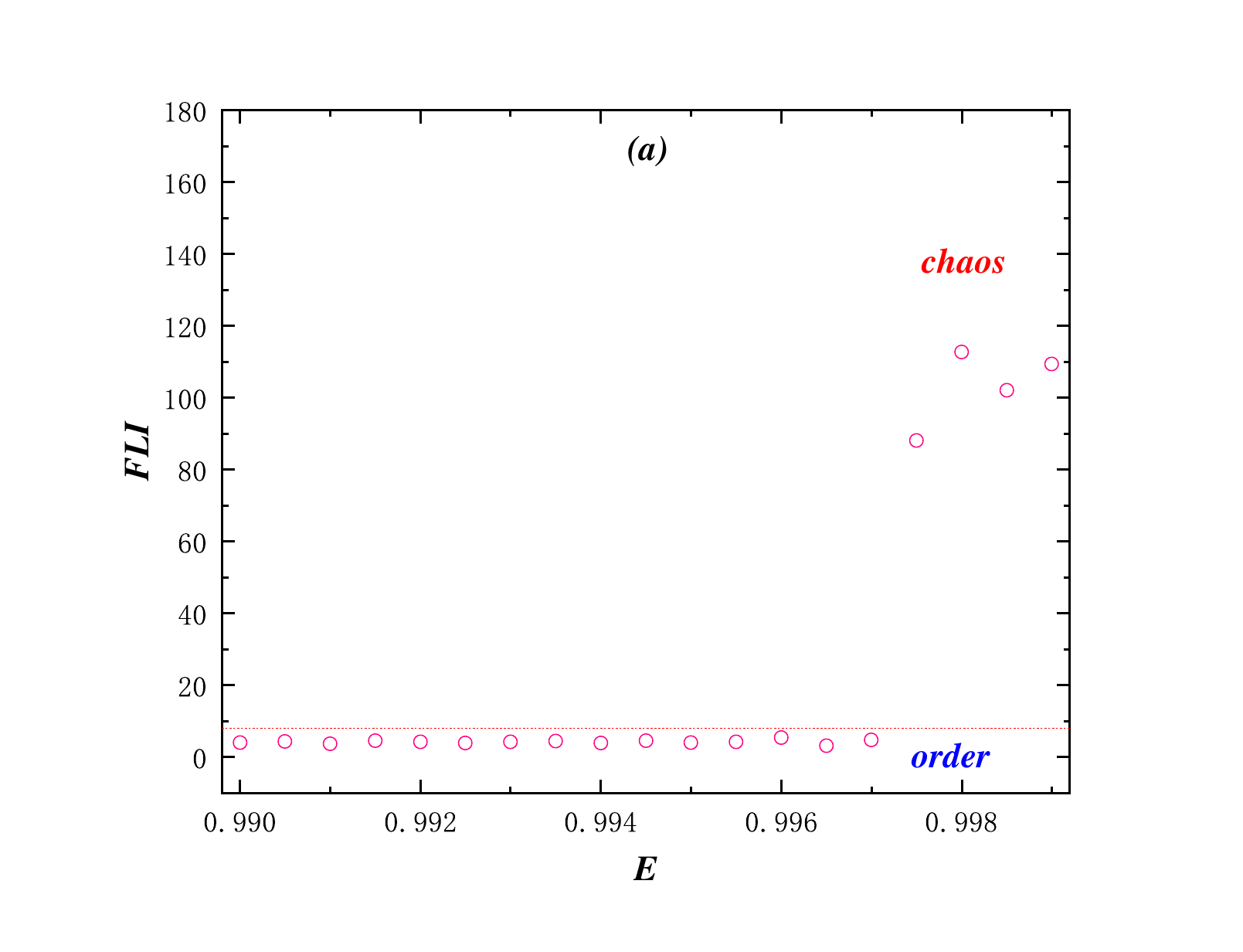}
	\end{subfigure}
	\hfill
	\begin{subfigure}{0.42\textwidth}
		\centering
		\includegraphics[width=\linewidth]{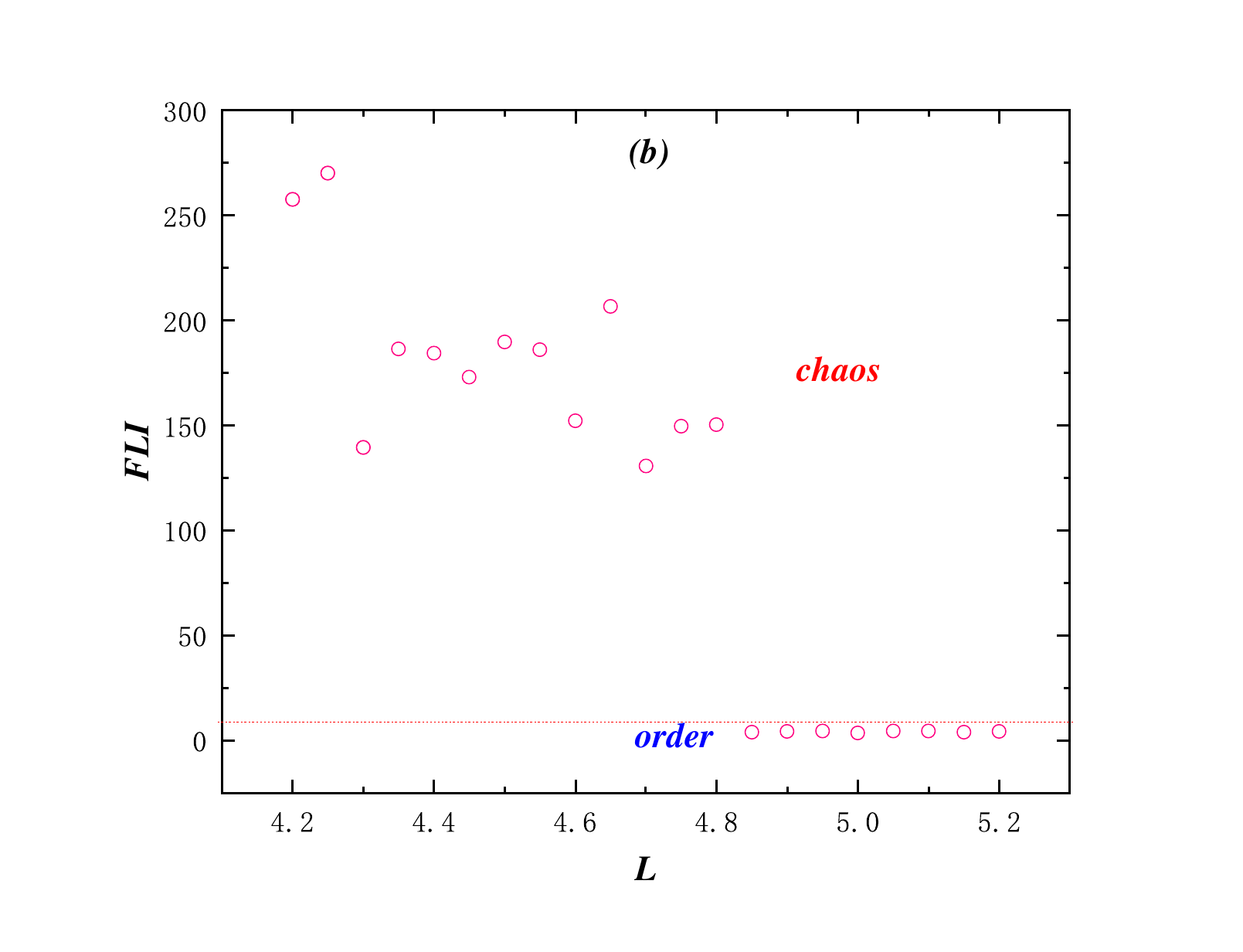}
	\end{subfigure}
	
	\vspace{0.5em}
	
	\begin{subfigure}{0.42\textwidth}
		\centering
		\includegraphics[width=\linewidth]{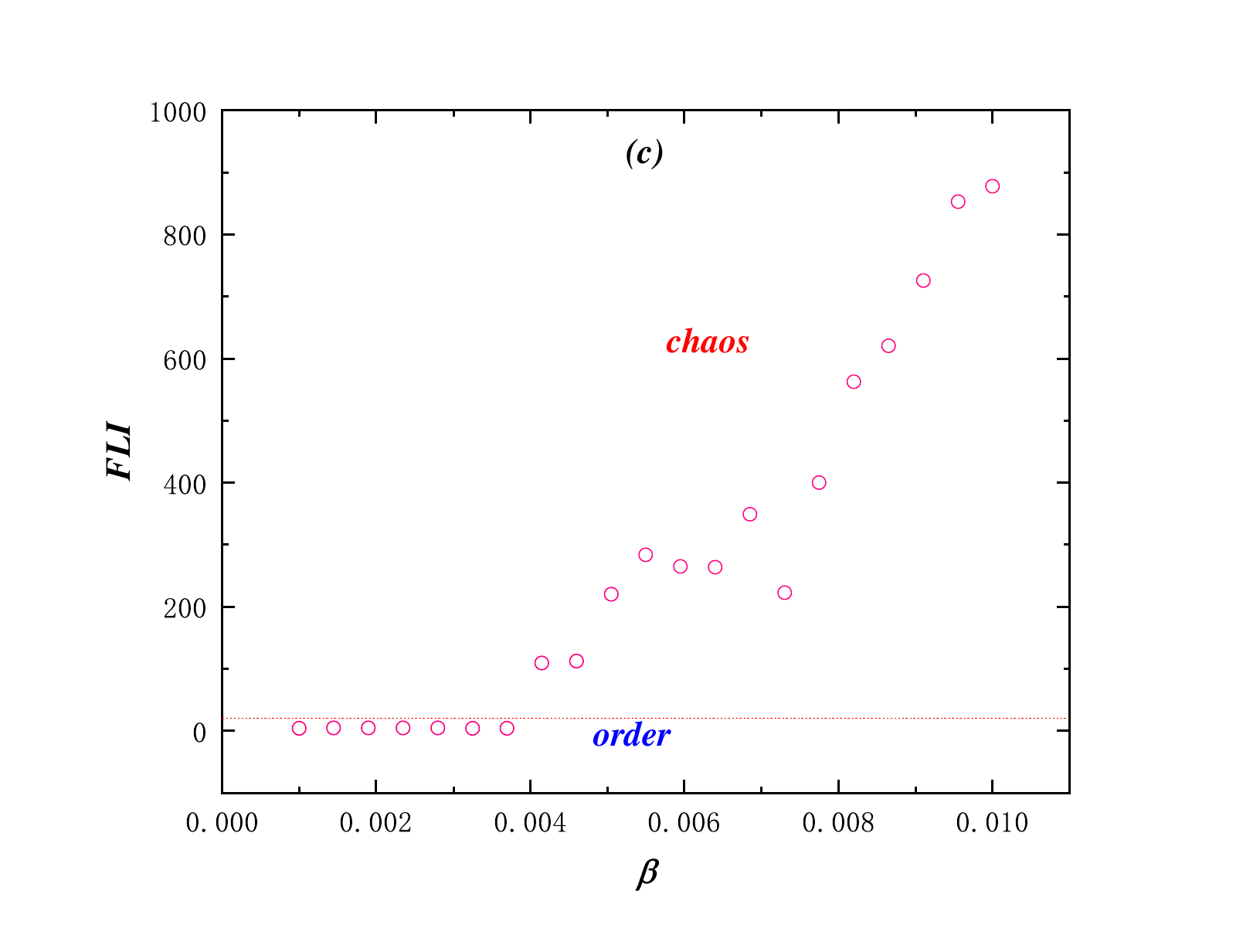}
	\end{subfigure}
	\hfill
	\begin{subfigure}{0.42\textwidth}
		\centering
		\includegraphics[width=\linewidth]{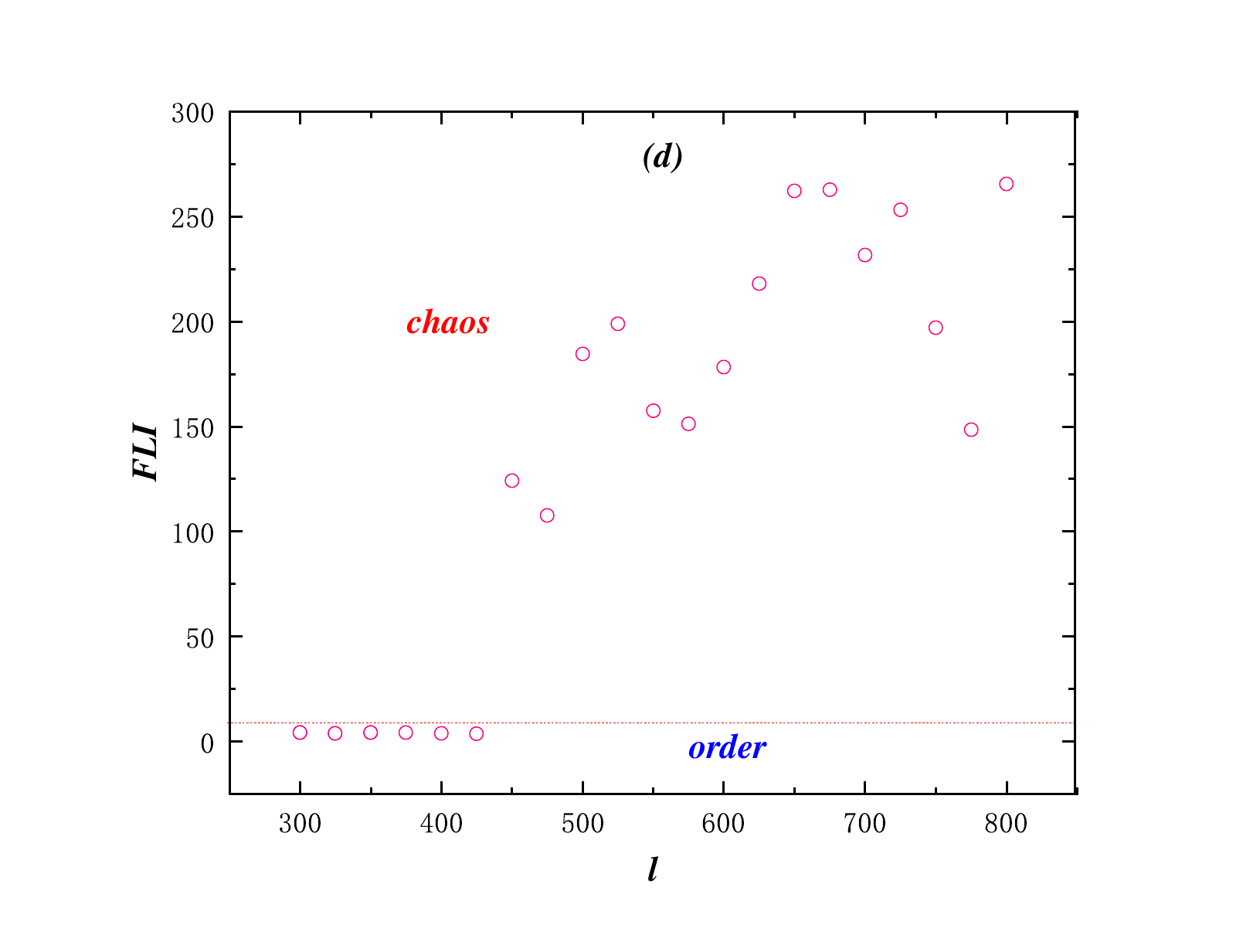}
	\end{subfigure}

    \vspace{0.5em}

   \begin{subfigure}{0.42\textwidth}
	    \centering
	    \includegraphics[width=\linewidth]{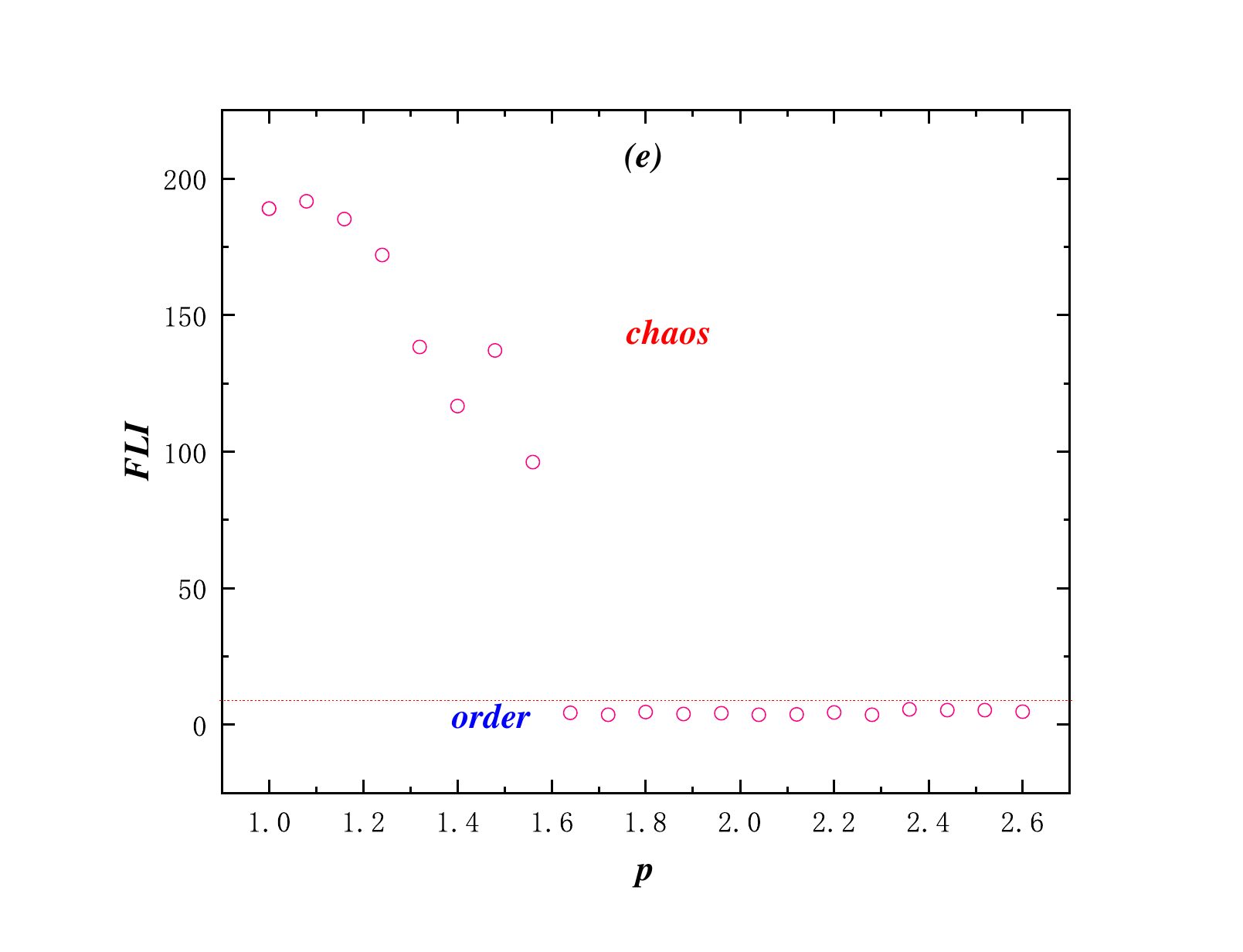}
   \end{subfigure}
	
	\caption{Same as Fig.~\ref{fig:3}, but for FLI. Here, the integration time is  $\tau = 2\times10^{6}$.}
	\label{fig:4}
   \end{figure}

  Fig.~\ref{fig:4} shows the FLI after the integration time $\tau = 2\times10^{6}$ as a function of each parameter. Every circle corresponds to a different orbit, and the fixed parameters in panels (a)--(e) are the same as in Fig.~\ref{fig:3}(a)--(e). The FLIs of regular orbits all lie below 9, while those of chaotic orbits are never smaller than 88.043. We therefore take $\mathrm{FLI}=9$ as the criterion: an orbit with $\mathrm{FLI}\ge9$ is chaotic, and one with $\mathrm{FLI}<9$ is regular. In Fig.~\ref{fig:4}(a), 19 orbits are computed, and the motion changes abruptly from regular to chaotic between $E=0.997$ and $E=0.9975$, so the critical energy lies in this interval. Fig.~\ref{fig:4}(b) uses 21 orbits to study $L$. The motion is chaotic for $L\le4.8$ and regular for $L\ge4.85$, so the critical value lies between them. In Fig.~\ref{fig:4}(c), 21 orbits with $\beta\in[1\times10^{-3},\,9.55\times10^{-3}]$ are computed, and the transition from regular to chaotic motion occurs near $\beta=3.8\times10^{-3}$. Fig.~\ref{fig:4}(d) shows the dependence on $l$, which also has a well defined critical interval: the motion is regular for $l\le425$ and chaotic for $l\ge450$. Finally, Fig.~\ref{fig:4}(e) shows that chaos dominates for $p\le1.56$, while regular motion appears from $p\ge1.64$ and persists as $p$ increases further.
  
  The values of $l$ used in Figs.~\ref{fig:3} and~\ref{fig:4} ($l=300$--$800$) are much larger than the critical value $l_c\approx4.5$ of the first-order phase transition at $p=1$, so those parameter sets are suited to
  showing how each parameter acts on the orbits, but not to a comparison with the
  critical points of the first-order phase transition. To bring $l$ and $p$ into the
  same range as $(l_c,p_c)$, we change the parameters in the following analysis to
  $E=0.995$, $L=6.25$, $\beta=1.5$ and $r_0=2.7$, with $\tau=2\times10^{4}$ and
  $h=0.1$. The particle then moves in a region closer to the black hole, where the
  AdS term $r^2/l^2$ in $f(r)$ is comparable with the other terms and the orbits
  respond more sensitively to changes of $l$ and $p$. Since $\beta=qB$ is
  dimensionless and a large value corresponds to a particle with a large charge-to-mass
  ratio, the magnetic field can still be treated as a test field that does not
  change the background metric, as assumed in Section~\ref{LyCKBH}.

\begin{figure}[!tbp]
	\centering
	\begin{subfigure}{0.42\textwidth}
		\centering
		\includegraphics[width=\linewidth]{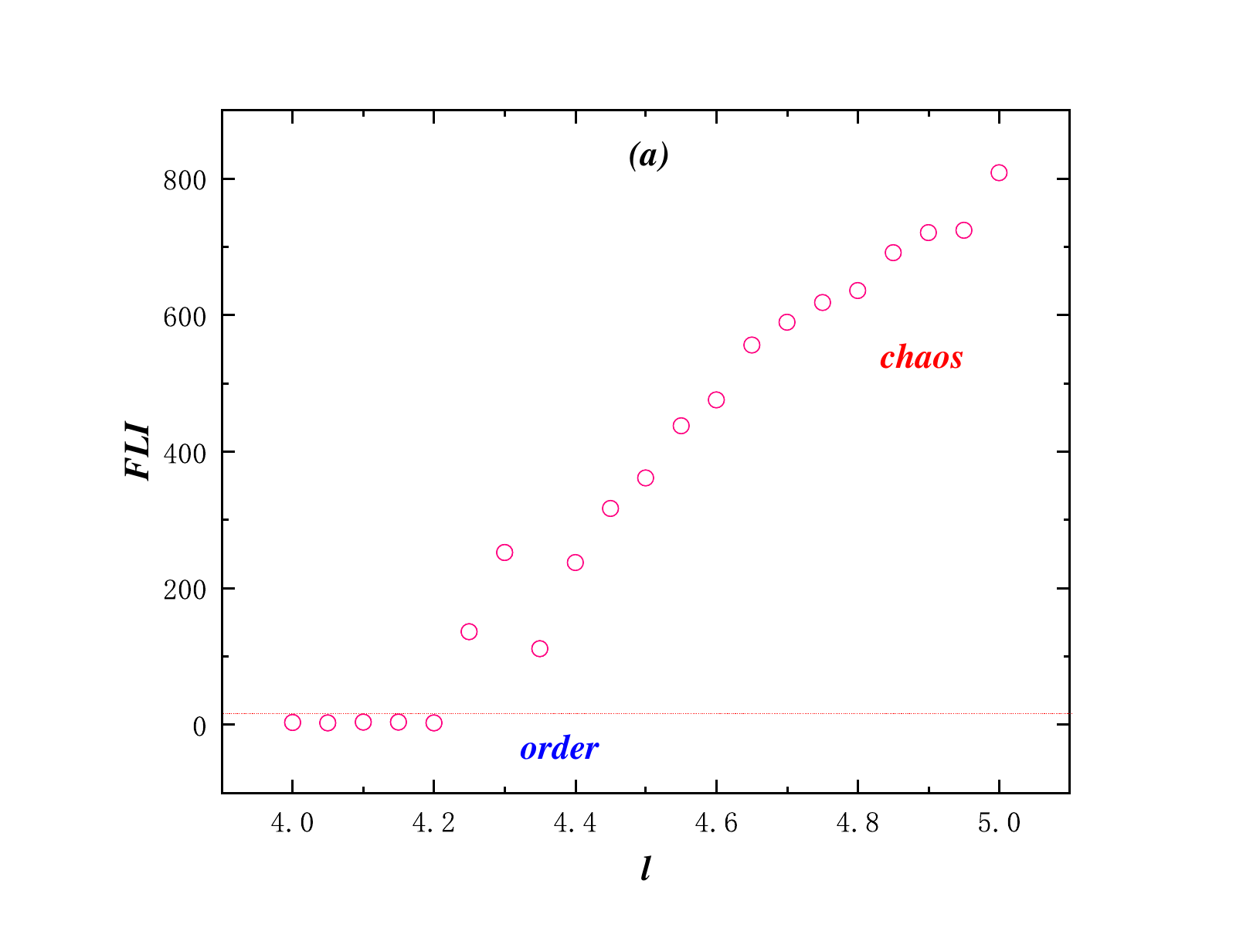}
	\end{subfigure}
	\hfill
	\begin{subfigure}{0.42\textwidth}
		\centering
		\includegraphics[width=\linewidth]{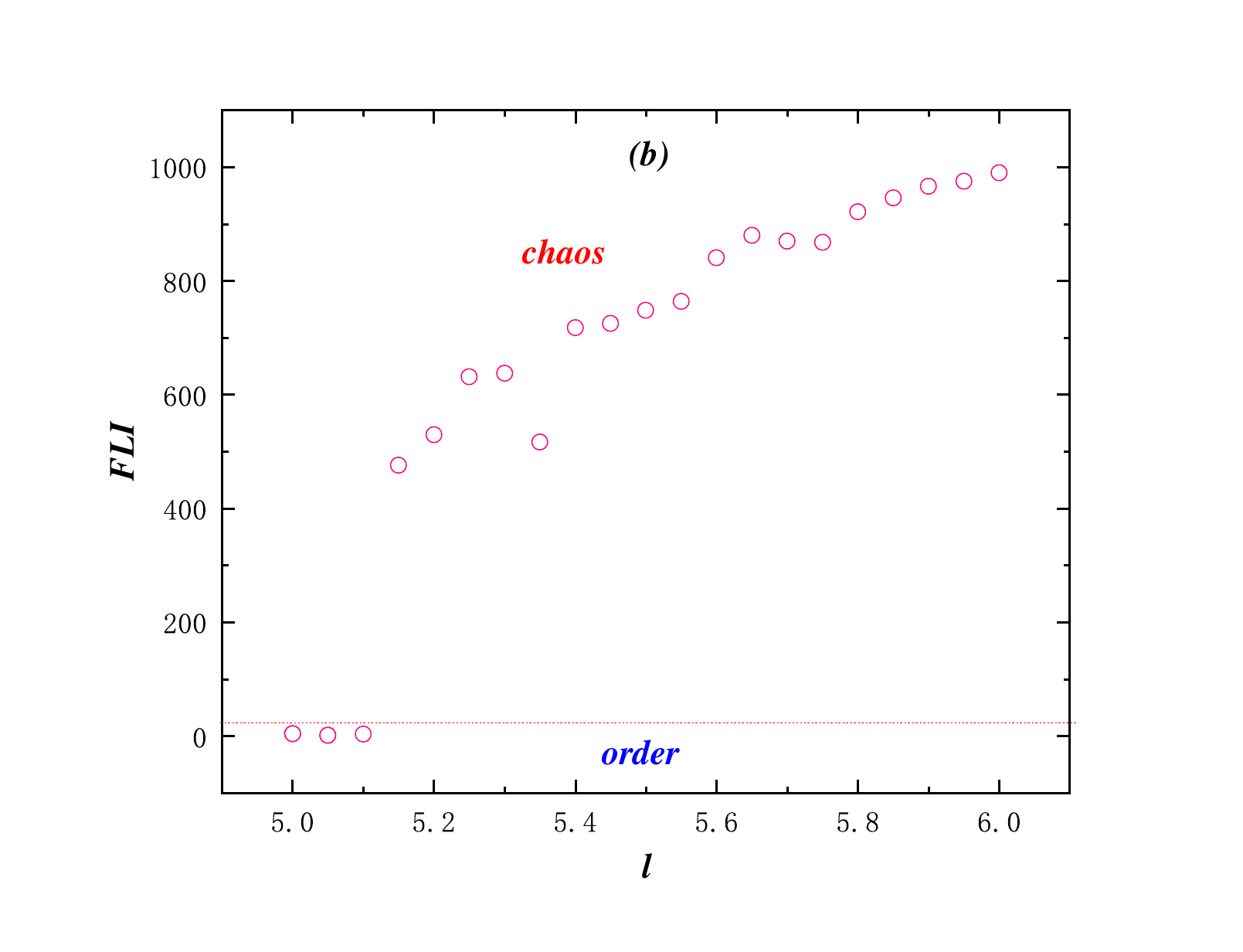}
	\end{subfigure}
	
	\vspace{0.5em}
	
	\begin{subfigure}{0.42\textwidth}
		\centering
		\includegraphics[width=\linewidth]{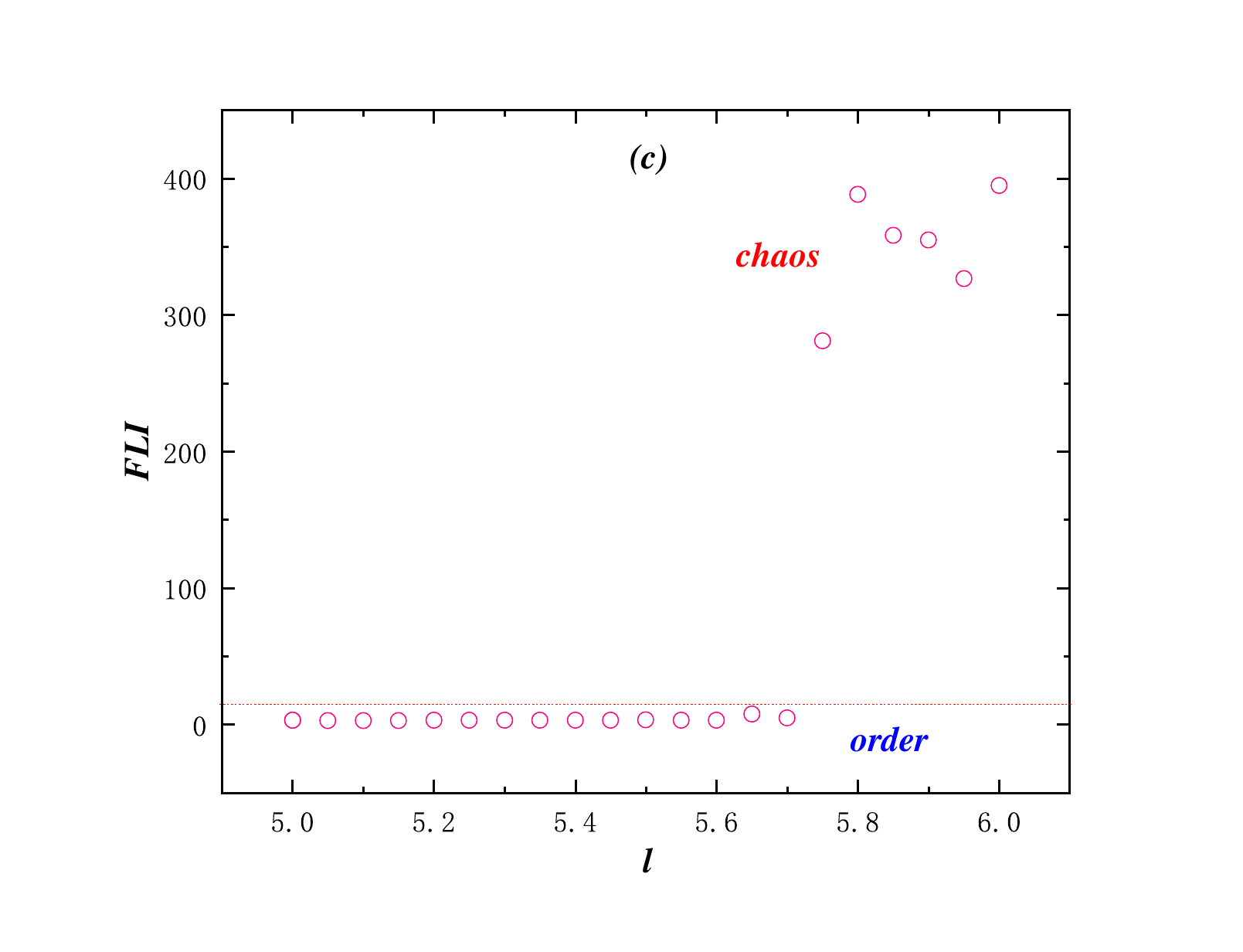}
	\end{subfigure}
	\hfill
	\begin{subfigure}{0.42\textwidth}
		\centering
		\includegraphics[width=\linewidth]{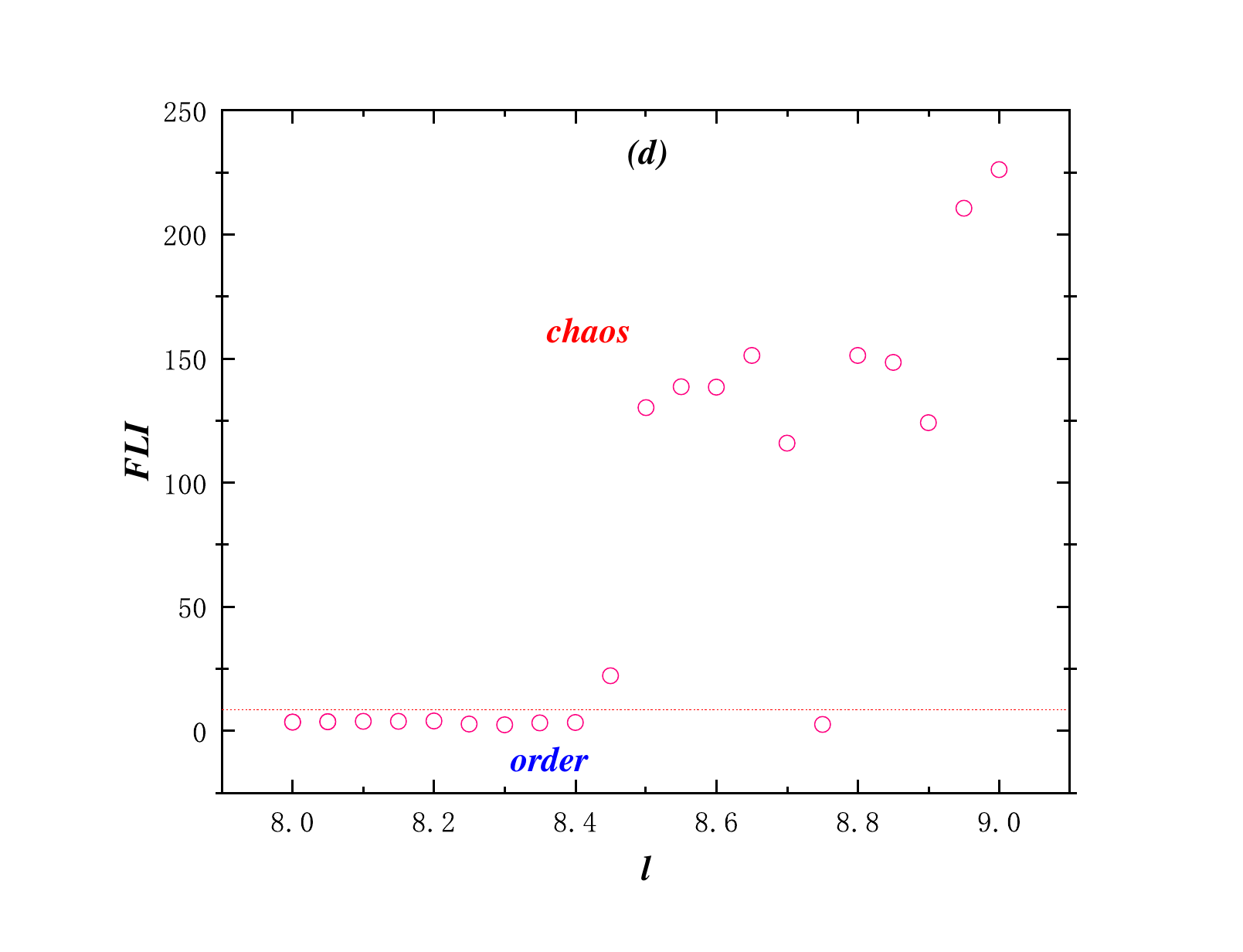}
	\end{subfigure}
	\caption{FLI as a function of the AdS radius $l$ for different values of the charge parameter $p$: (a) $p=1.0$, (b) $p=1.2$, (c) $p=1.5$, and (d) $p=2.0$. The other parameters are fixed at $E=0.995$, $L=6.25$, $\beta=1.5$, and $M=1$, with initial conditions $r_0=2.7$, $\theta_0=\pi/2$, and $p_r=0$.  The integration time is $\tau=2\times10^{4}$ and the step size is $h=0.1$.}
	\label{fig:7}
\end{figure}

\begin{figure}[!tbp]
	\centering
	\begin{subfigure}{0.42\textwidth}
		\centering
		\includegraphics[width=\linewidth]{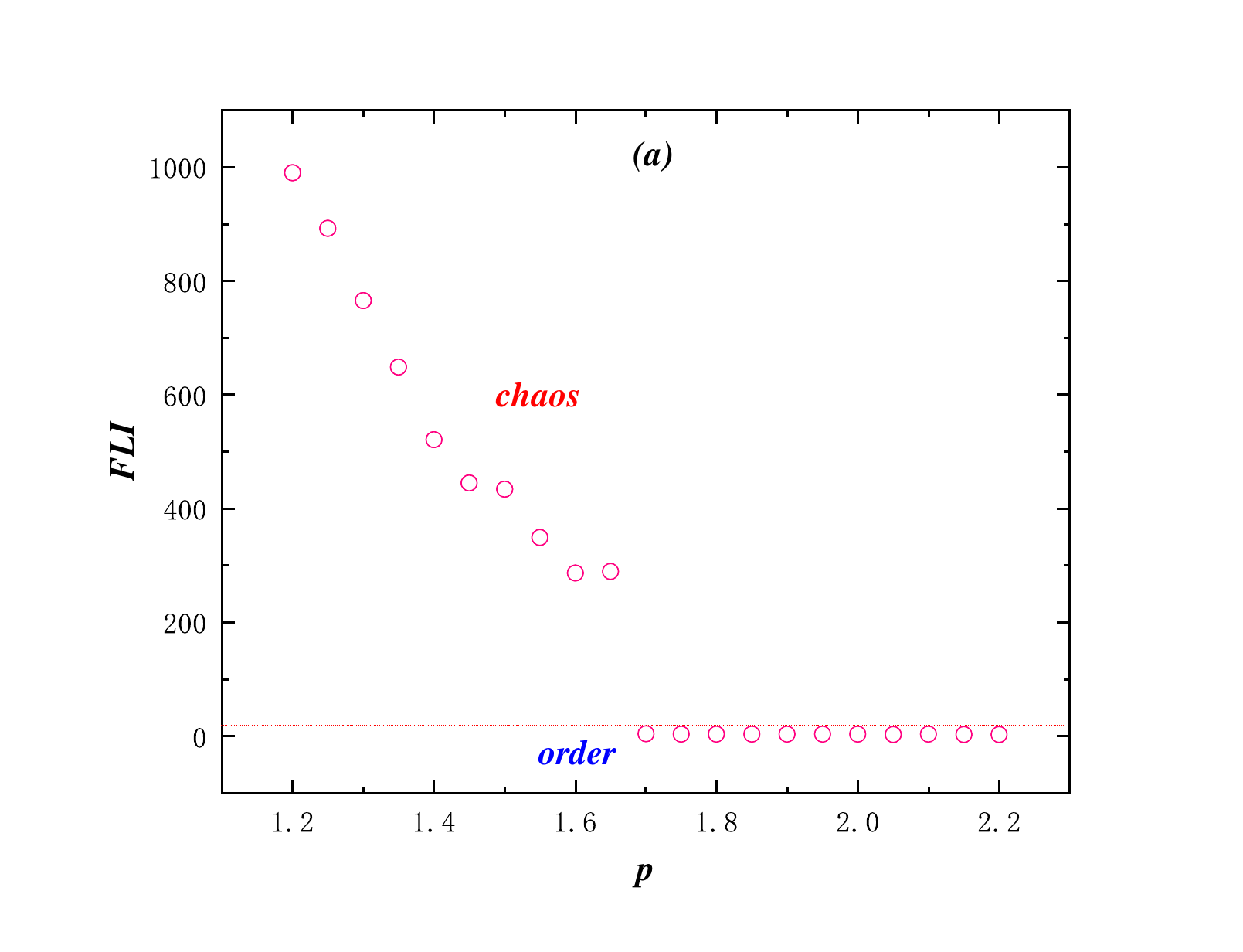}
	\end{subfigure}
	\hfill
	\begin{subfigure}{0.42\textwidth}
		\centering
		\includegraphics[width=\linewidth]{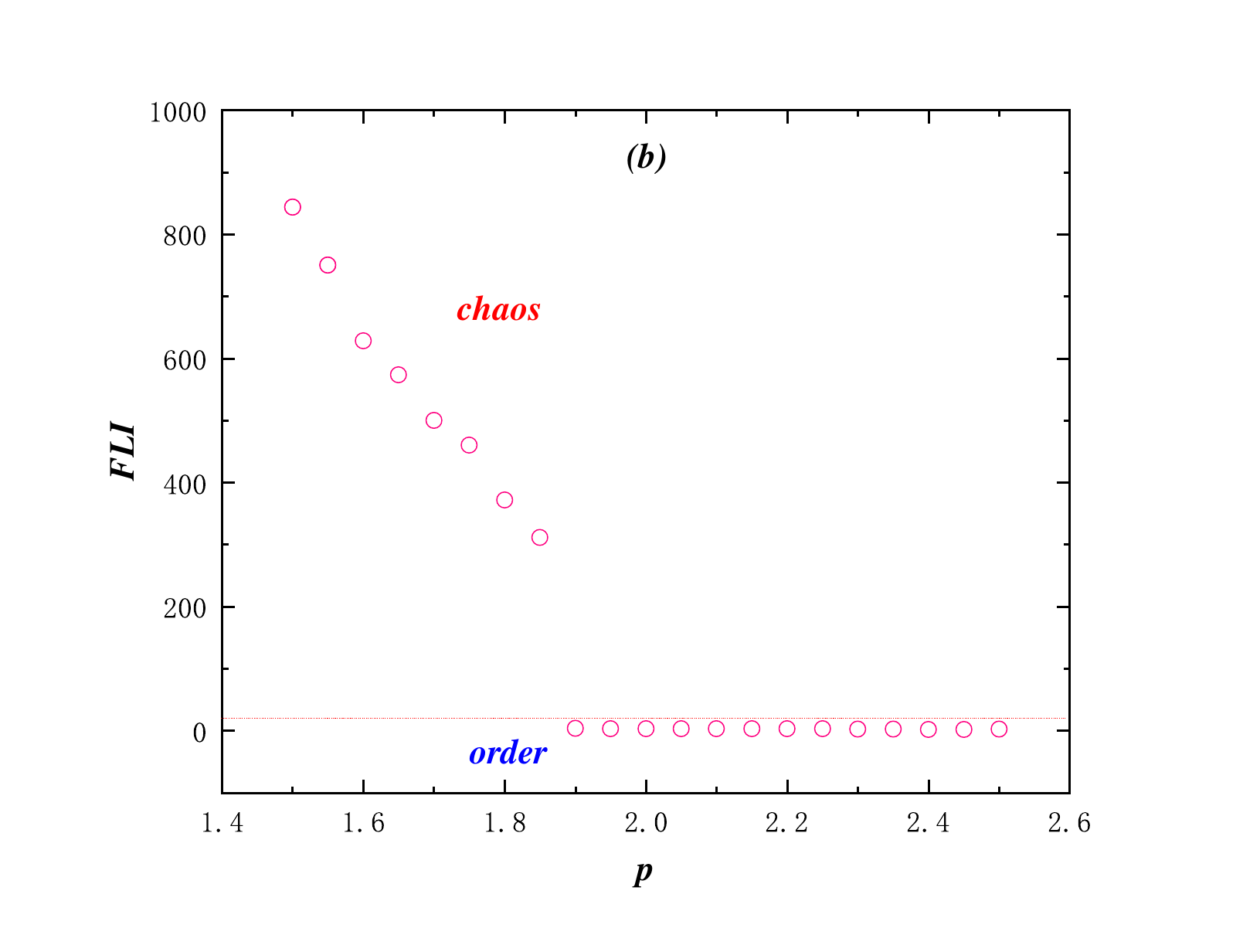}
	\end{subfigure}
	
	\vspace{0.5em}
	
	\begin{subfigure}{0.42\textwidth}
		\centering
		\includegraphics[width=\linewidth]{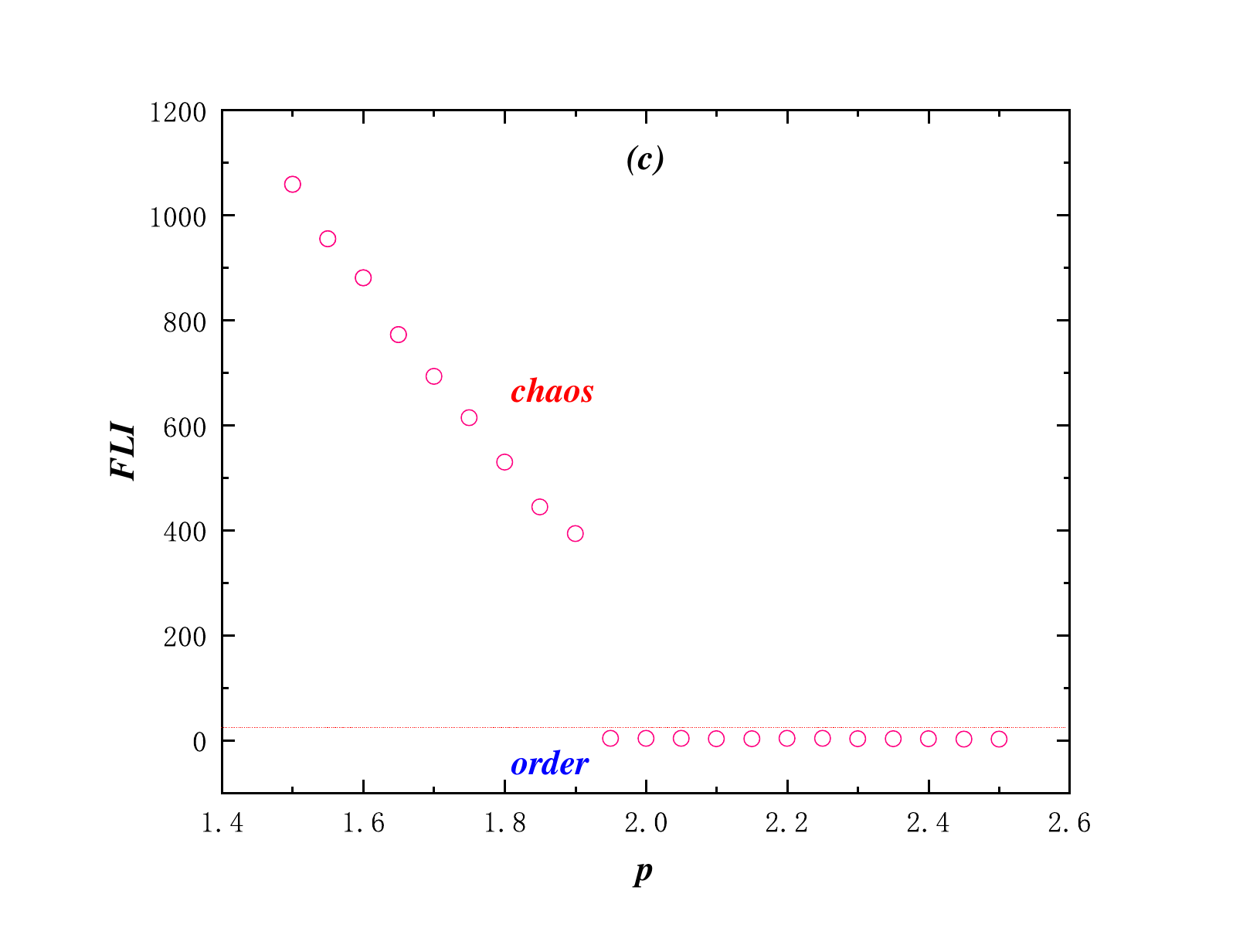}
	\end{subfigure}
	\hfill
	\begin{subfigure}{0.42\textwidth}
		\centering
		\includegraphics[width=\linewidth]{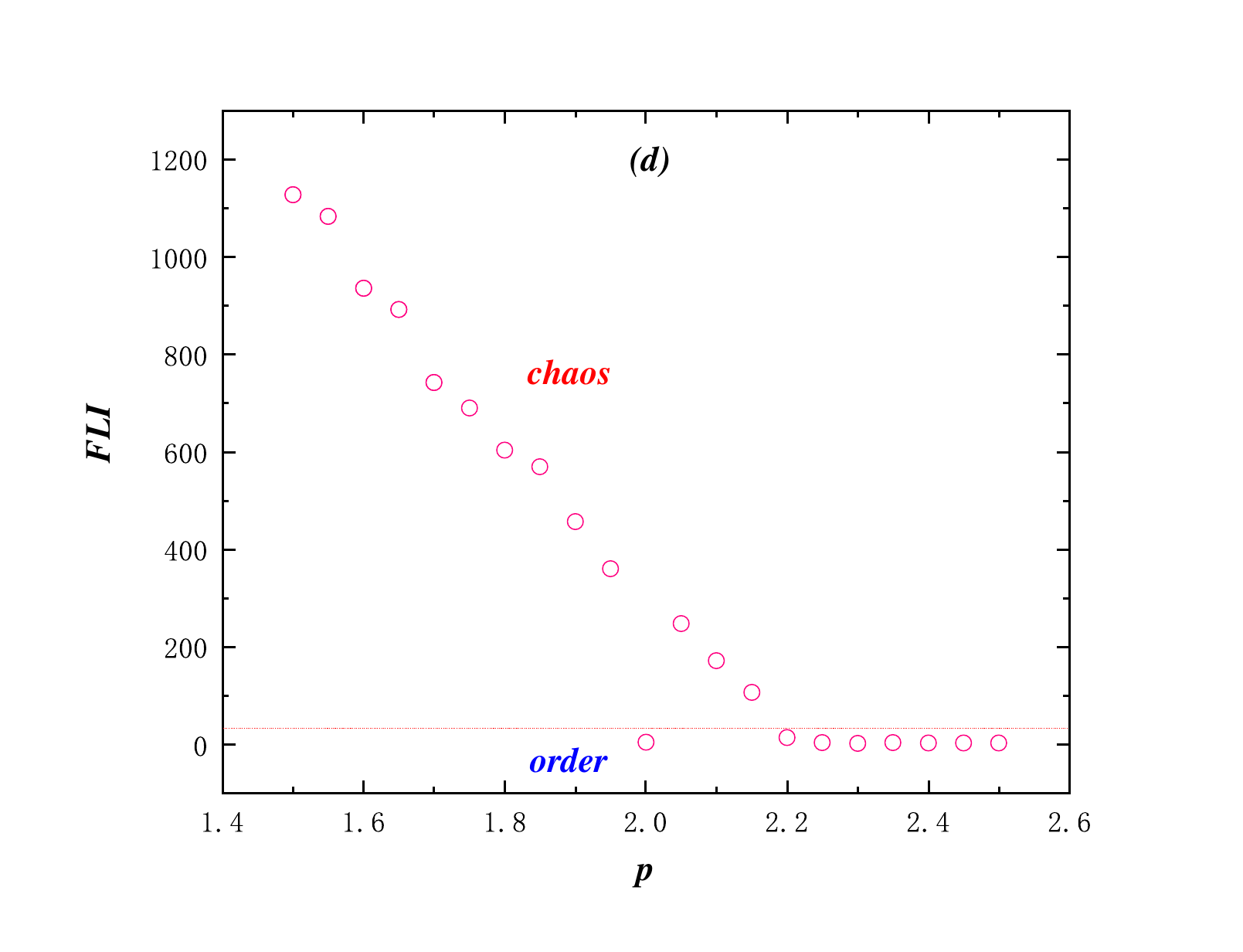}
	\end{subfigure}
	\caption{FLI as a function of the charge parameter $p$ for different values of the AdS radius $l$: (a) $l=6$, (b) $l=8$, (c) $l=10$, and (d) $l=12$. The other parameters are fixed at $E=0.995$, $L=6.25$, $\beta=1.5$, and $M=1$, with initial conditions $r_0=2.7$, $\theta_0=\pi/2$, and $p_r=0$.  The integration time is $\tau=2\times10^{4}$ and the step size is $h=0.1$.}
	\label{fig:8}
\end{figure}

Figs.~\ref{fig:7} and~\ref{fig:8} show the FLI at the integration time $\tau=2\times10^{4}$ as a function of the AdS radius $l$ and the charge parameter $p$, respectively. Each circle stands for one orbit, and 21 orbits are computed in each panel. In both figures, the string correction parameter is $\alpha'=1$, the black hole mass
is $M=1$, and the initial conditions are $\theta_0=\pi/2$ and $p_r=0$. All regular orbits have $\mathrm{FLI}<15$, while the smallest FLI among chaotic orbits is 22.09. We therefore take $\mathrm{FLI}=15$ as the criterion, shown as a horizontal line in each panel: orbits with $\mathrm{FLI}\ge15$ are chaotic and those with $\mathrm{FLI}<15$ are regular.

Fig.~\ref{fig:7} gives the FLI versus $l$ for four values of $p$. In Fig.~\ref{fig:7}(a), $p=1.0$, the orbits are regular for $l\le4.2$ and become chaotic from $l\approx4.25$, after which the FLI rises roughly steadily with $l$. In Fig.~\ref{fig:7}(b), $p=1.2$, and the critical value lies between $l=5.1$ and $l=5.15$. In Fig.~\ref{fig:7}(c), $p=1.5$, the orbits remain regular up to $l\approx5.7$ and are chaotic from $l\approx5.75$. In Fig.~\ref{fig:7}(d), $p=2.0$, the transition occurs near $l\approx8.45$, and an isolated regular orbit appears at $l\approx8.75$ inside the chaotic region. Overall, the critical value of the AdS radius $l$ increases with the charge parameter $p$.

Fig.~\ref{fig:8} gives the FLI versus $p$ for four values of $l$. In Fig.~\ref{fig:8}(a), $l=6$, chaotic orbits dominate for $p\le1.65$ and regular orbits appear from $p\ge1.7$. In Fig.~\ref{fig:8}(b), $l=8$, the critical value lies between $p=1.85$ and $p=1.9$, and in Fig.~\ref{fig:8}(c), $l=10$, between $p=1.9$ and $p=1.95$. In Fig.~\ref{fig:8}(d), $l=12$, the orbits are chaotic up to $p\approx2.15$, apart from one isolated regular orbit near $p=2.0$, and regular for $p\ge2.2$. In all four panels the FLI of the chaotic orbits decreases as $p$ increases, so a larger charge parameter $p$ makes the motion more regular. The critical value of the charge parameter $p$ also increases with the AdS radius $l$.

Figs.~\ref{fig:7} and~\ref{fig:8} show that the orbits undergo an order--chaos transition as $l$ or $p$ varies.
Since this black hole undergoes a first-order phase transition~\cite{Pourhassan2024}, we compare the transition points obtained from Figs.~\ref{fig:7} and~\ref{fig:8} with the critical points of the thermodynamic first-order phase transition, and the results are listed in Table~\ref{tab:compare}.

The critical points of the thermodynamic first-order phase transition are defined as follows. For the $\alpha'$-corrected Reissner--Nordstr\"om--AdS black hole, the pressure is $P=3/(8\pi l^{2})$, and the critical point is determined by the condition $\partial P/\partial v=\partial^{2}P/\partial v^{2}=0$~\cite{Pourhassan2024}. For fixed $p$ and $\alpha'$, the AdS radius satisfying this condition is denoted $l_c$; for fixed $l$ and $\alpha'$, the charge parameter satisfying it is denoted $p_c$. The transition points of the orbital dynamics are taken from Figs.~\ref{fig:7} and~\ref{fig:8}: for fixed $p$, the AdS radius in the interval separating regular and chaotic orbits is denoted $l_t$; for fixed $l$, the corresponding charge parameter is denoted $p_t$. Note that in the extended phase space the black hole mass is not fixed but is determined by the horizon radius through the mass formula of \cite{Pourhassan2024}; at the critical points $(l_c,p_c)$ it therefore takes values different from $M=1$ (with $p/\sqrt2M\approx0.6$, so the outer horizon exists). In the orbital calculations, however, we fix $M=1$ as the unit of mass, so for the larger values of $p$ used there the background does not necessarily possess an event horizon. The comparison below is therefore made only in the $(l,p)$ parameter plane, for the direction and trend of the variations, and does not imply that the two sets of parameters describe the same spacetime.

When $p$ increases, $l_c$ increases and so does $l_t$; likewise, both $p_c$ and $p_t$ grow with $l$. The thermodynamic first-order phase transition exists for $l>l_c$ (that is, $p<p_c$), and chaotic orbits also appear on the side of larger $l$ and smaller $p$, so the two have the same direction, although their boundaries do not coincide.

The transition points of the orbital dynamics are consistent in trend with the critical points of the thermodynamic first-order phase transition, which indicates a certain correlation between the order--chaos transition of the particle orbits and the thermodynamic first-order phase transition of the black hole. However, the two are not equal in value. This difference may arise from the particle parameters: $l_c$ and $p_c$ are determined only by $\alpha'$ and $p$ or $l$, whereas $l_t$ and $p_t$ may in principle also depend on $E$, $L$, $\beta$ and $r_0$, where $\beta$ comes from the external magnetic field in the Hamiltonian. The correlation is therefore qualitative, and its quantitative form remains to be studied.
\begin{table}[!tbp]
	\centering
	\caption{Comparison between the critical points of the first-order phase transition and the transition points of the orbital dynamics. In the upper block $p$ is fixed and $l$ is varied (regular $\to$ chaos); in the lower block $l$ is fixed and $p$ is varied (chaos $\to$ regular). The other parameters are $E=0.995$, $L=6.25$, $\beta=1.5$, $r_0=2.7$.}
	\label{tab:compare}
	\setlength{\tabcolsep}{12pt}
	\begin{tabular}{ccc}
		\hline\hline
		Fixed parameter & First-order critical point & Dynamics transition \\
		\hline
		$p=1.0$ & $l_c=4.541$ & $l_t=4.20$--$4.25$ \\
		$p=1.2$ & $l_c=5.354$ & $l_t=5.10$--$5.15$ \\
		$p=1.5$ & $l_c=6.585$ & $l_t=5.70$--$5.75$ \\
		$p=2.0$ & $l_c=8.658$ & $l_t=8.40$--$8.45$ \\
		\hline
		$l=6$  & $p_c=1.358$ & $p_t=1.65$--$1.70$ \\
		$l=8$  & $p_c=1.842$ & $p_t=1.85$--$1.90$ \\
		$l=10$ & $p_c=2.321$ & $p_t=1.90$--$1.95$ \\
		$l=12$ & $p_c=2.798$ & $p_t=2.15$--$2.20$ \\
		\hline\hline
	\end{tabular}
    \label{tab:1}
\end{table}

	\subsection{The impact of two parameters acting simultaneously}
	
		\begin{figure}[!tbp]
		\centering
		\begin{subfigure}{0.42\textwidth}
			\centering
			\includegraphics[width=\linewidth]{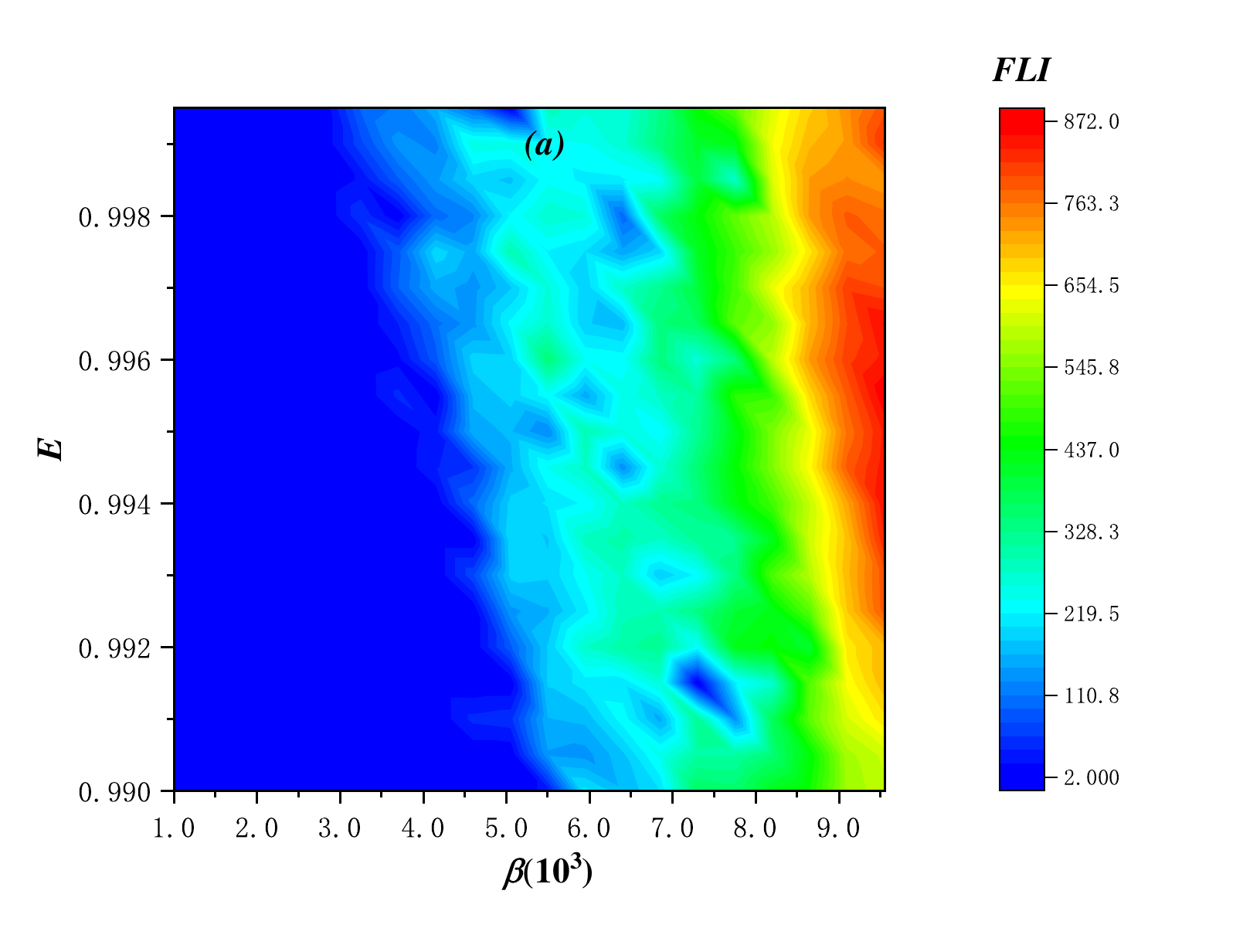}
		\end{subfigure}
		\hfill
		\begin{subfigure}{0.42\textwidth}
			\centering
			\includegraphics[width=\linewidth]{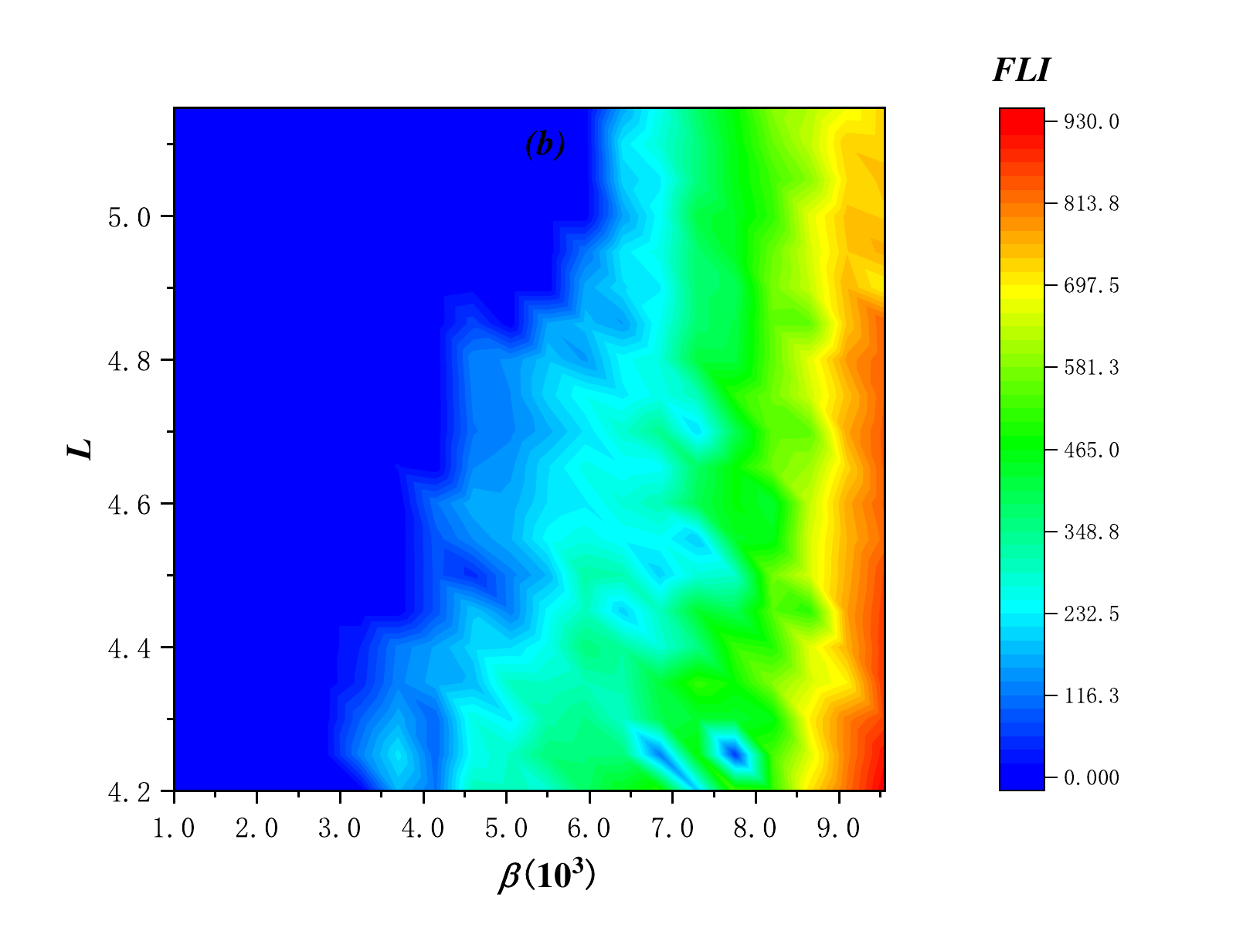}
		\end{subfigure}
		
		\vspace{0.5em}
		
		\begin{subfigure}{0.42\textwidth}
			\centering
			\includegraphics[width=\linewidth]{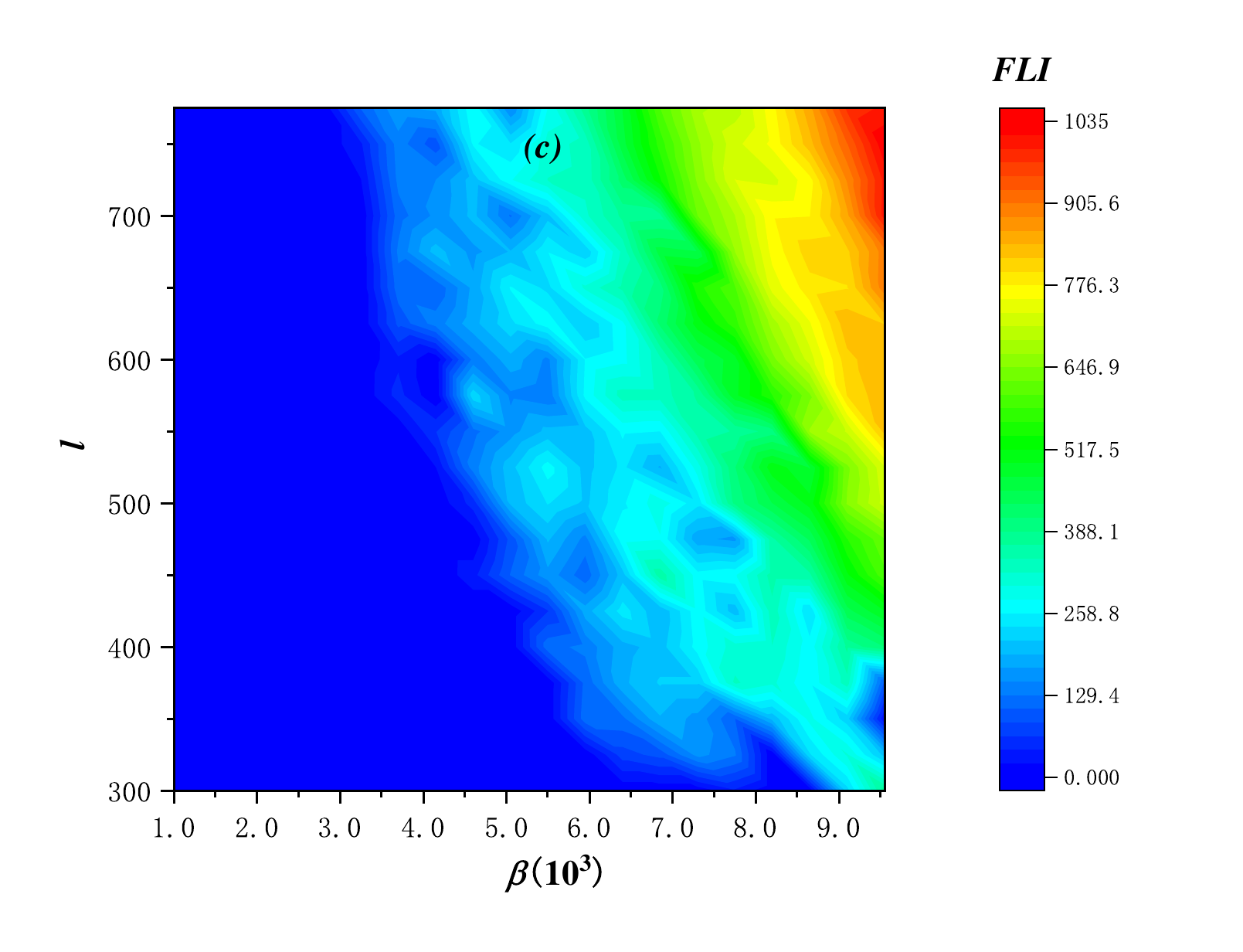}
		\end{subfigure}
		\hfill
		\begin{subfigure}{0.42\textwidth}
			\centering
			\includegraphics[width=\linewidth]{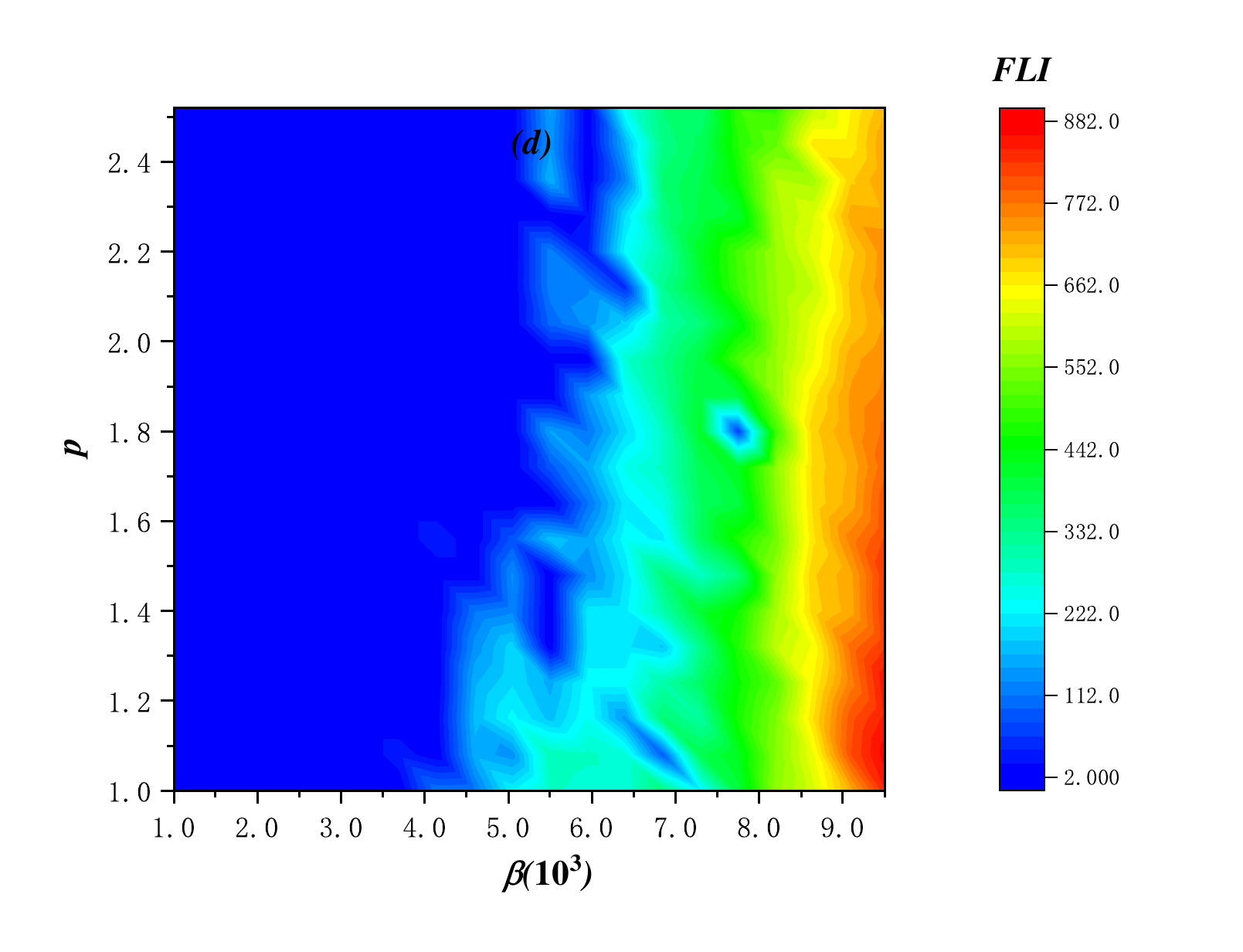}
		\end{subfigure}
		
	\caption{Distributions of the FLI in two-dimensional parameter planes, computed with an integration time of  $\tau = 2\times10^{6}$. (a) $(\beta, E)$ with $L = 4.6$, $l = 560$, and $p = 1$. (b) $(\beta, L)$ with $E = 0.995$, $l = 560$, and $p = 1$. (c) $(\beta, l)$ with $E = 0.995$, $L = 4.6$, and $p = 1$. (d) $(\beta, p)$ with $E = 0.995$, $L = 4.6$, and $l = 560$.}
		\label{fig:5}
	\end{figure}
\begin{figure}[!tbp]
	\centering
	\begin{subfigure}{0.42\textwidth}
		\centering
		\includegraphics[width=\linewidth]{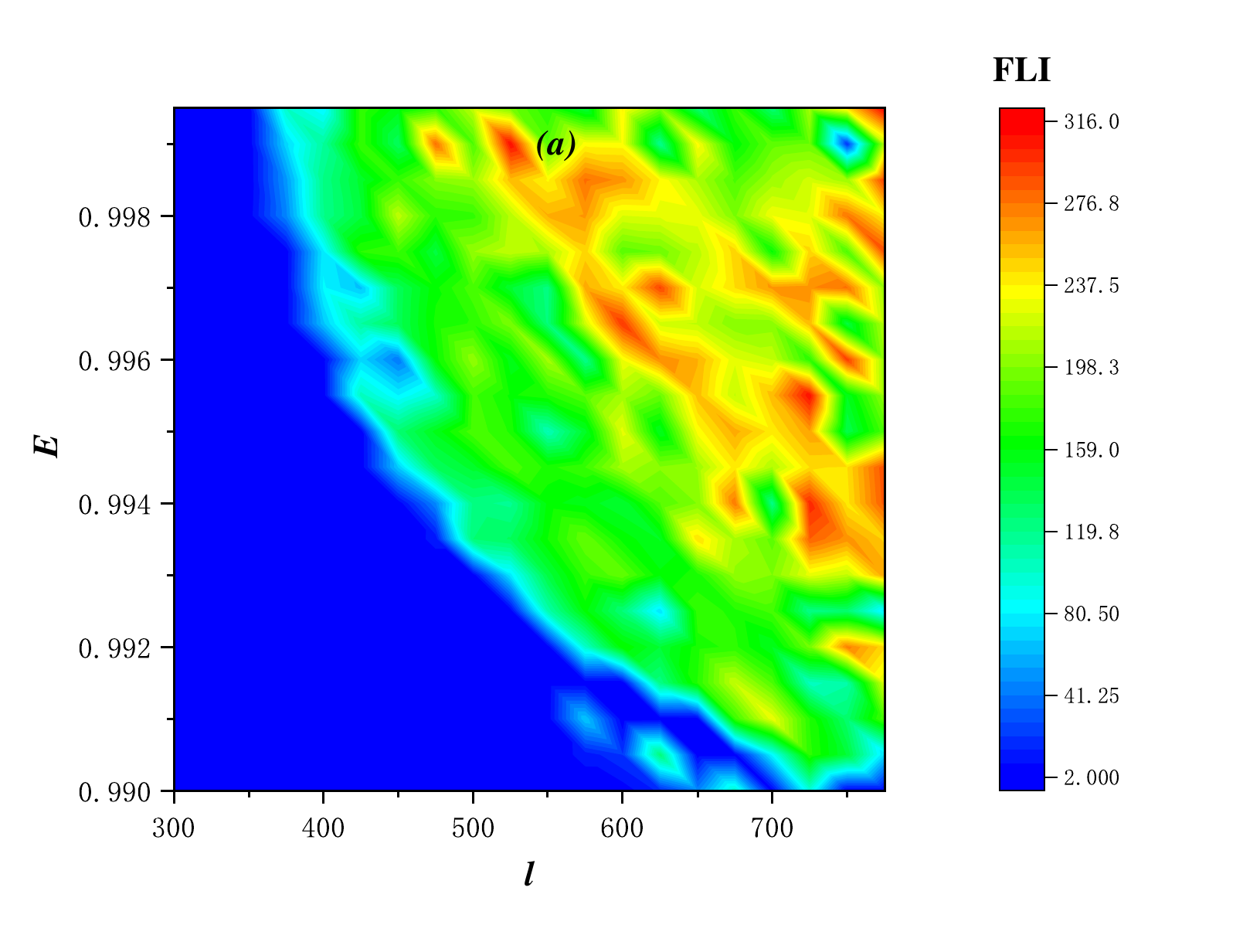}
	\end{subfigure}
	\hfill
	\begin{subfigure}{0.42\textwidth}
		\centering
		\includegraphics[width=\linewidth]{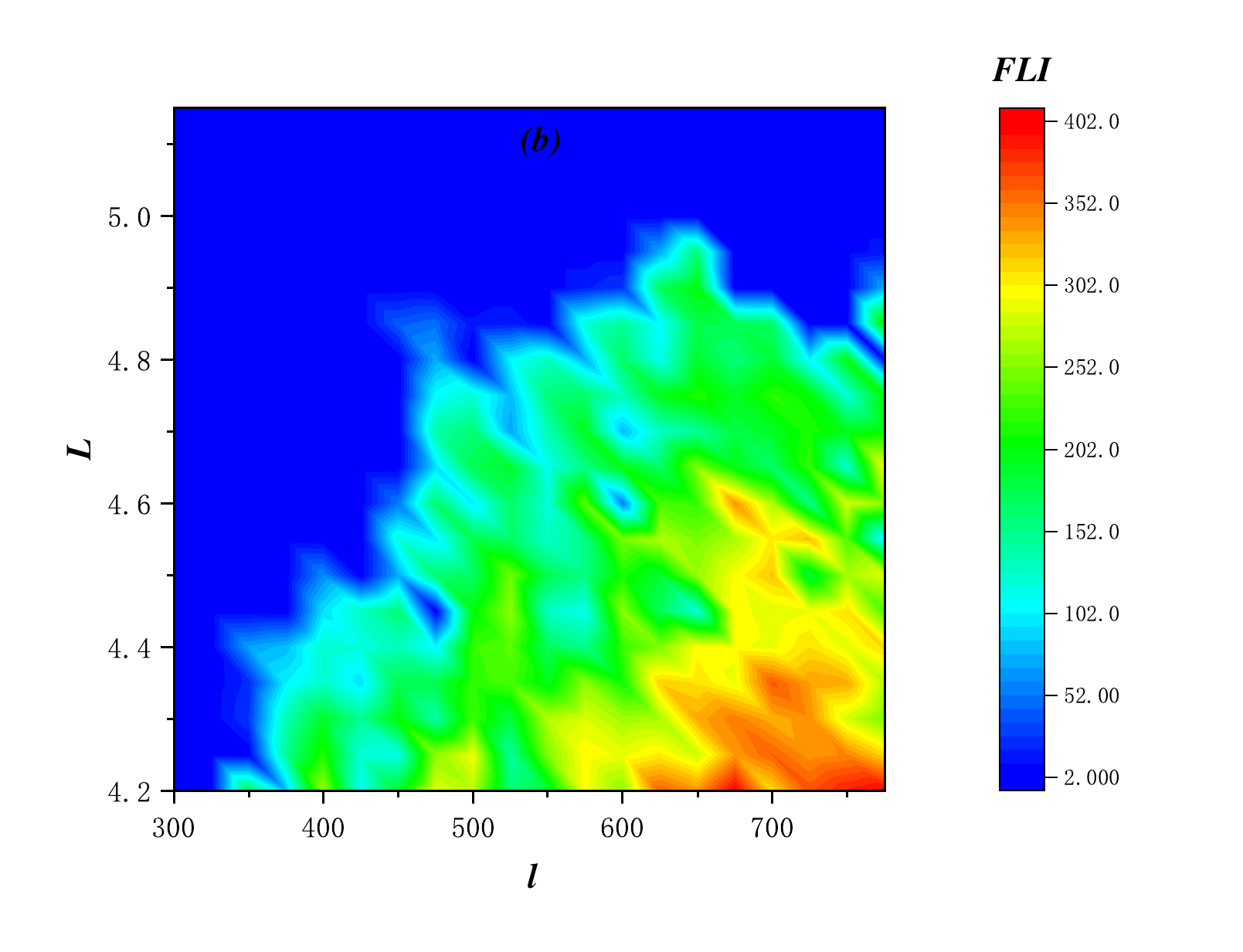}
	\end{subfigure}
	
	\vspace{0.5em}
	
	\begin{subfigure}{0.42\textwidth}
		\centering
		\includegraphics[width=\linewidth]{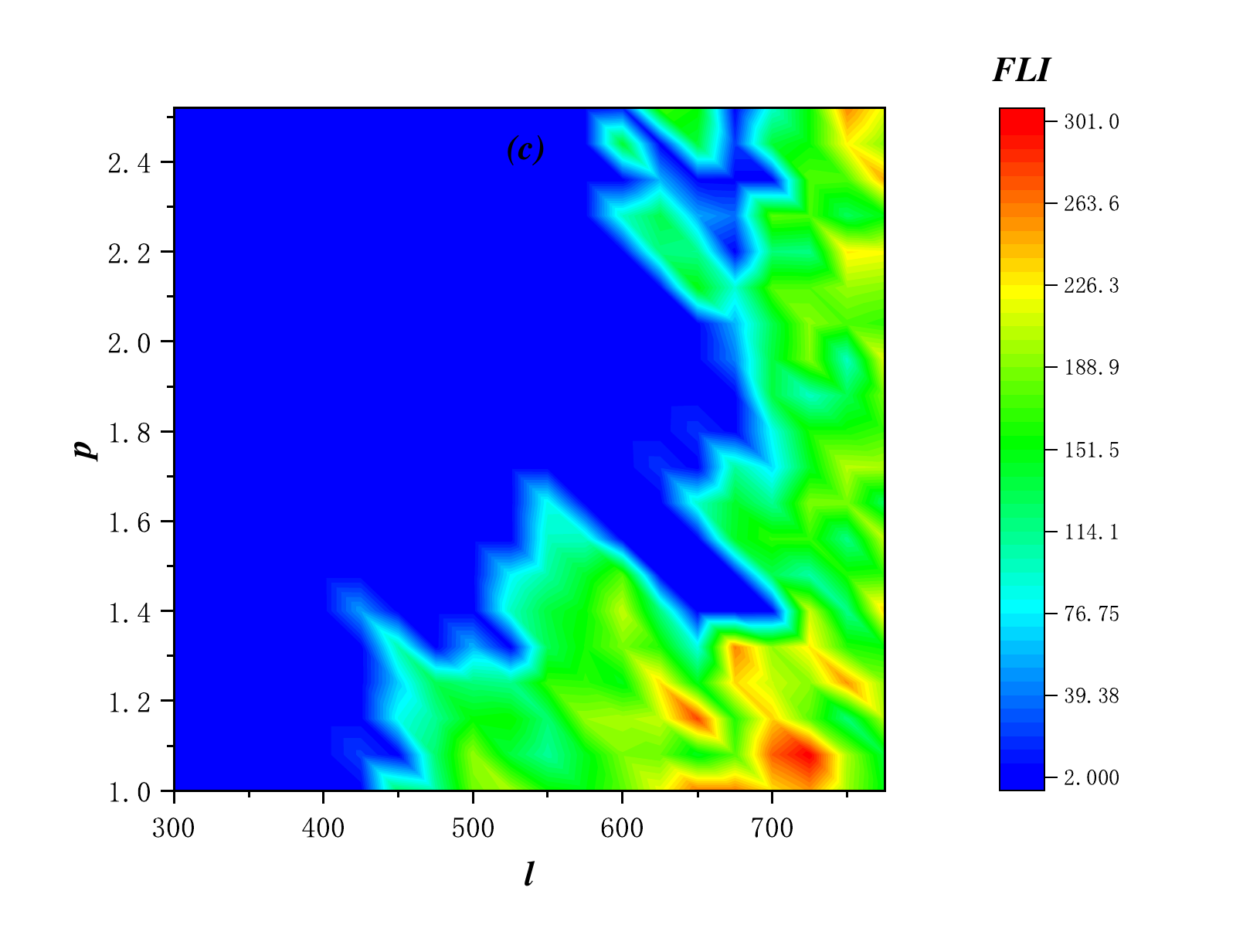}
	\end{subfigure}
	
\caption{Distributions of the FLI in two-dimensional parameter planes, computed with an integration time of $\tau = 2\times10^{6}$. (a) $(l, E)$ with $L = 4.6$, $\beta = 5\times10^{-3}$, and $p = 1$. (b) $(l, L)$ with $E = 0.995$, $\beta = 5\times10^{-3}$, and $p = 1$. (c) $(l, p)$ with $E = 0.995$, $L = 4.6$, and $\beta = 5\times10^{-3}$.}
	\label{fig:6}
\end{figure}

Figs.~\ref{fig:5} and~\ref{fig:6} show the distributions of the FLI in two-dimensional parameter spaces. The FLI is computed after an integration time of $\tau = 2\times10^{6}$, and $\mathrm{FLI} = 9$ is taken as the threshold between ordered and chaotic motion. The color changes from dark blue (ordered motion) through light blue and green to red as chaos grows stronger, where light blue and green correspond to slowly developing chaos and red to rapid chaotic onset.

Fig.~\ref{fig:5}(a) shows the $(\beta, E)$ space with $L = 4.6$, $l = 560$ and $p = 1$. For small $\beta$ the region is dark blue and the motion is ordered. As $\beta$ increases, green regions appear and chaos begins to grow, and the larger $E$ is, the smaller the $\beta$ required for chaos to emerge. The green transition band contains several dark blue spots, which indicate local regular islands embedded in the chaotic background. As $\beta$ and $E$ increase further, the color turns from green to red, so chaos prevails throughout the region where both are relatively large.

Fig.~\ref{fig:5}(b) shows the $(\beta, L)$ space with $E = 0.995$, $l = 560$ and $p = 1$. For small $\beta$, the system remains ordered however $L$ varies within the chosen range. As $\beta$ increases, the color first turns green, with blue spots inside the green region that are fewer than in Fig.~\ref{fig:5}(a), and then turns red, indicating the emergence of chaos. The larger $L$ is, the larger the $\beta$ required for chaos to emerge, so the ordered region extends toward larger $\beta$. For $\beta \ge 9 \times 10^{-3}$, the motion is dominated by chaos.

Fig.~\ref{fig:5}(c) shows the $(\beta, l)$ space with $E = 0.995$, $L = 4.6$ and $p = 1$. For small $\beta$ the system is regular, and chaos develops gradually as $\beta$ increases; the larger $l$ is, the more the ordered region shrinks toward smaller $\beta$. Unlike Figs.~\ref{fig:5}(a) and~\ref{fig:5}(b), the green region in Fig.~\ref{fig:5}(c) contains very few blue spots, which suggests that chaos forms gradually.

Fig.~\ref{fig:5}(d) shows the $(\beta, p)$ space with $E = 0.995$, $L = 4.6$ and $l = 560$. Its overall structure is broadly similar to that of Fig.~\ref{fig:5}(b), but the boundary between order and chaos is nearly vertical, so a change of $p$ has little effect on the transition. The interior of the green region also differs: Fig.~\ref{fig:5}(b) has irregular blue spots, whereas Fig.~\ref{fig:5}(d) has a small blue island at $\beta \approx 7.8 \times 10^{-3}$ and $p \approx 1.8$, that is, an ordered orbit embedded in a chaos-dominated region, showing that ordered orbits can coexist with a chaotic environment.

Fig.~\ref{fig:6}(a) shows the $(l, E)$ space with $L = 4.6$, $\beta = 5 \times 10^{-3}$ and $p = 1$. The ordered region lies in the lower-left corner and its boundary runs along the diagonal, so the system generally passes gradually from order to chaos as $l$ and $E$ increase. Unlike Fig.~\ref{fig:5}, when both $l$ and $E$ are large, the green transition region contains several localized orange-red spots and short strips, resembling ``islands within islands''. These red patches are regions of locally high FLI against the weakly chaotic green background, which suggests that more strongly chaotic orbits cluster within the transition or weakly chaotic region. They interleave with the surrounding green region and reflect a multiscale structure in which weak and strong chaos coexist. Another blue island appears at still larger $l$ and $E$, which again shows the coexistence of ordered orbits in a chaotic environment.

Fig.~\ref{fig:6}(b) shows the $(l, L)$ space with $E = 0.995$, $\beta = 5 \times 10^{-3}$ and $p = 1$. The motion is mainly ordered for small $l$ or large $L$. Chaos reappears for large $l$ and small $L$, and the most evident chaotic region lies in $l \in [600, 775]$ and $L \in [4.2, 4.4]$. The green weakly chaotic zone between the ordered and chaotic regions still contains a few blue spots.

Fig.~\ref{fig:6}(c) shows the $(l, p)$ space with $E = 0.995$, $L = 4.6$ and $\beta = 5 \times 10^{-3}$. The system is ordered for very small $l$. As $l$ increases, chaos first appears at small $p$ and then extends toward larger $p$; when $l$ approaches the upper limit of the range, almost the whole range of $p$ becomes chaotic and the role of $p$ is weakened. For large $l$, the strongest chaos is concentrated in two regions, located in $l \in [600, 775]$, $p \in [1.0, 1.3]$ and $l \in [735, 775]$, $p \in [2.3, 2.51]$.

In summary, the analysis of the chaotic dynamics of the charged particle reveals clearly different parameter effects. Taken individually, increasing the energy $E$, the magnetic parameter $\beta$ or the parameter $l$ promotes chaos, while increasing the angular momentum $L$ or $p$ enhances order. When two parameters act together, the manner of their action depends on the pair: in the $(\beta, E)$ and $(\beta, p)$ spaces the boundary between order and chaos is nearly vertical, so $\beta$ plays the dominant role while $E$ and $p$ only shift the transition slightly; in the $(\beta, L)$ and $(\beta, l)$ spaces and in all the spaces of Fig.~\ref{fig:6} the boundary runs along the diagonal, so $L$ or $l$ and the other parameter jointly determine the state of motion. It should be emphasized that the presence of the magnetic parameter $\beta$ is the fundamental reason why chaos arises in the system.

\subsection{Physical interpretation}

A larger energy $E$  endows the particle with greater kinetic energy. The particle then covers a wider range of $r$ and $\theta$ and experiences the magnetic-field-induced coupling more strongly, which increases the degree of chaos; thus the system undergoes a transition from order to chaos as $E$ increases. The angular momentum $L$ acts in the opposite manner: a larger $L$ confines the particle to a narrower region and enlarges the ordered region.

The magnetic parameter $\beta$  is the primary origin of chaos. In the absence of the magnetic field, the background is spherically symmetric, the motion possesses an additional conserved quantity, and the system is integrable. The magnetic field breaks this symmetry and couples the radial and angular motions; a larger $\beta$  implies stronger coupling and more pronounced chaos. This accounts for the nearly vertical boundary between order and chaos in the $(\beta,E)$ and $(\beta,p)$ distributions, where $\beta$ plays the dominant role.

When $p$ increases, $f(r)$ rises near and outside the horizon and its zero moves inward, so the outer horizon radius $r_h$ shrinks and the entropy $S$ decreases accordingly. According to \cite{Pourhassan2024}, the two horizons approach each other as $p$ increases and merge at $p_{\rm cri}=\sqrt{2}M$, after which the outer horizon disappears. Meanwhile, the higher $f(r)$ raises the barrier felt by the particle and reduces its accessible region, and the system changes from chaos to order. The horizon structure, the entropy, and the motion thus evolve in the same direction. The horizon description, however, is valid only for $p<p_{\rm cri}$, whereas the particle moves far outside the horizon, where $f(r)$ continues to increase with $p$ even for $p>p_{\rm cri}$. The transition from chaos to order is therefore explained by the barrier, while the horizon and the entropy merely follow the same trend.

The parameter $l$ works in the opposite manner. A larger $l$ reduces the term $r^{2}/l^{2}$ in $f(r)$ and lowers $f(r)$, which pushes the outer horizon outward and increases $r_h$ and $S$. The barrier becomes lower, the accessible region of the particle grows, and the system changes from order to chaos. It is also noted in \cite{Pourhassan2024} that the outer horizons disappear as $l$ decreases, which again corresponds to lower entropy and more regular motion.

The pressure $P=3/(8\pi l^{2})$, the volume $V=4\pi r_h^{3}/3$ and the entropy $S=\pi r_h^{2}$ are given in \cite{Pourhassan2024}. The pressure depends only on $l$; it decreases as $l$ increases and is not affected by $p$. The thermodynamic first-order phase transition occurs when $P<P_c$, and the critical pressure $P_c$ depends on $p$: the smaller $p$ is, the higher $P_c$ is. For fixed $p$, increasing $l$ lowers $P$ below $P_c$, and the transition appears in the region $l>l_c$; for fixed $l$, decreasing $p$ raises $P_c$ above $P$, and the transition appears in the region $p<p_c$. Both cases correspond to $P<P_c$, that is, to the side of larger $l$ and smaller $p$ in the parameter plane. Chaos also appears on this side in the particle orbits, so the two share the same direction.

The condition $P<P_c$ points in the same direction as the onset of chaos of the particle. From $P=3/(8\pi l^{2})$ one has $r^{2}/l^{2}=(8\pi P/3)\,r^{2}$, so the pressure is exactly the coefficient of the term in $f(r)$ that confines the particle. A higher pressure means stronger confinement, a smaller accessible region, and more regular motion; a lower pressure means weaker confinement, a larger accessible region, and chaos appears more easily. The low-pressure side required by the phase transition is therefore the side on which the AdS confinement of the particle is weaker and chaos is more likely.

\section{Conclusions}\label{LyCKBH3}

This paper investigates the chaotic motion of a charged test particle around an $\alpha'$-corrected Reissner--Nordstr\"om--anti-de Sitter black hole~\cite{Pourhassan2024} placed in an external magnetic field. We decompose the Hamiltonian into nine integrable parts to build explicit symplectic integrators.
	
Using Poincar\'e sections and the fast Lyapunov indicator (FLI), and with the string-correction parameter fixed at $\alpha'=1$, we examine the effects of $E$, $L$, $\beta$, $l$ and $p$. The chaotic region grows as $E$, $\beta$ or $l$ increases and shrinks as $L$ or $p$ increases. Each parameter has a well-defined critical interval: $E\in(0.997,\,0.9975)$ (for $p=2$), $L\in(4.8,\,4.85)$, $\beta\approx3.8\times10^{-3}$, $l\in(425,\,450)$ and $p\in(1.56,\,1.64)$. When two parameters vary together, the boundary between order and chaos is nearly vertical in the $(\beta,E)$ and $(\beta,p)$ planes, so $\beta$ dominates. In the $(\beta,L)$ and $(\beta,l)$ planes and in all the planes of Fig.~\ref{fig:6}, the boundary runs along the diagonal, so the two parameters jointly determine the state of motion. Regular islands embedded in a chaotic background, and strongly chaotic patches inside weakly chaotic regions, are also found, which shows that ordered and chaotic orbits can coexist.
	
These results have a simple physical interpretation. A larger $E$ lets the particle cover a wider range of $r$ and $\theta$ and feel the magnetic coupling more strongly, which promotes chaos, whereas a larger $L$ confines the particle to a narrower region and favours order. The magnetic parameter $\beta$ is the root cause of chaos: it breaks the spherical symmetry of the background and couples the radial and angular motions, so a larger $\beta$ means stronger coupling. A larger $p$ raises $f(r)$, which raises the potential barrier felt by the particle and reduces its accessible region, so the motion becomes more regular; the shrinking of the outer horizon radius $r_h$ and of the entropy $S$ merely follows the same trend. A larger $l$ lowers $f(r)$ and enlarges the accessible region, so chaos appears more easily. Since the pressure $P=3/(8\pi l^2)$ is the coefficient of the confining term $r^2/l^2$ in $f(r)$, a lower pressure means weaker AdS confinement and a greater tendency toward chaos.
	
We also compare the transition points $(l_t,p_t)$ of the orbital dynamics with the critical points $(l_c,p_c)$ of the thermodynamic first-order phase transition. Both increase together: $l_c$ and $l_t$ increase with $p$, and $p_c$ and $p_t$ increase with $l$. Chaotic orbits appear on the same side of the parameter plane as the first-order phase transition, namely at larger $l$ and smaller $p$. The two sets of values are not equal, and a quantitative relation, which may involve the particle parameters $E$, $L$, $\beta$ and $r_0$, remains to be studied. The correspondence between the order--chaos transition of the orbits and the first-order phase transition of the black hole suggests that orbital chaos may serve as a dynamical probe of black hole thermodynamics, although establishing this beyond the qualitative level requires further study.

\section*{Acknowledgement}
This work is supported by the Natural Science Foundation of China under
Grant No.\ 12473074.

\end{document}